\PassOptionsToPackage{dvipsnames,table}{xcolor} 
\documentclass[fleqn,10pt,twocolumn]{wlscirep}

\usepackage[T1]{fontenc}
\usepackage{times}
\usepackage[table]{xcolor}
\usepackage{graphicx}
\usepackage{amsmath}
\usepackage{amssymb}
\usepackage{mathtools}
\usepackage{bm}
\usepackage{units}
\usepackage{xspace}
\usepackage{glossaries}
\usepackage{enumitem}

\usepackage{float}
\usepackage{stfloats}
\usepackage{booktabs}
\usepackage{multirow}
\usepackage{makecell}
\usepackage{tabularx}
\usepackage{threeparttable}
\usepackage{caption}
\usepackage{subcaption}
\newcommand{\Ni}{N$_\mathrm{i}$\xspace}
\newcommand{\Ci}{C$_\mathrm{i}$\xspace}
\newcommand{\Ns}{N$_\mathrm{s}$\xspace}
\newcommand{\V}{V\xspace}   
\newcommand{\stk}[1]{\begin{tabular}[c]{@{}c@{}}#1\end{tabular}}

\title{A symmetry-breaking defect in diamond as a stringent test for machine-learned potentials}

\author[1]{Xiaoya Chang \thanks{Corresponding author: xiaoya.chang@aalto.fi}}
\author[2]{Yongchao Wu}
\author[3,4]{Arsalan Hashemi}
\author[3,4]{Mikko Karttunen}
\author[2]{Mikko Alava}
\author[1,5]{Tapio Ala-Nissila\thanks{Corresponding author: tapio.ala-nissila@aalto.fi}}

\affil[1]{MSP Group, Department of Applied Physics, Aalto University, P.O. Box 15600, FI-00076 Aalto, Espoo, Finland}
\affil[2]{CSM Group, Department of Applied Physics, Aalto University, P.O. Box 15600, FI-00076 Aalto, Espoo, Finland}
\affil[3]{European Laboratory for Learning and Intelligent Systems (ELLIS) Institute Finland, Maarintie 8, 02150 Espoo, Finland}
\affil[4]{Department of Technical Physics, University of Eastern Finland, P.O. Box 1627, FI-70211 Kuopio, Finland}
\affil[5]{Interdisciplinary Centre for Mathematical Modelling and Department of Mathematical Sciences, Loughborough University, Loughborough, Leicestershire LE11 3TU, United Kingdom}

\begin{abstract}   
Defects govern the functionality of many materials, yet their subtle structural distortions and complex energy landscapes pose challenges for machine-learned interatomic potentials (MLIPs).
Here, we construct a dataset of nitrogen-related defects in diamond and compare the performance of MLIPs trained from scratch with that of foundation models used both with and without fine-tuning.
Going beyond conventional energy and force errors, we evaluate defect energetics, migration barriers, off-center distortions, and learned atomic representations.
We find that fine-tuning does not yield accuracy gains over training from scratch when sufficient defect-specific data are available.
Notably, MIRAP matches or surpasses well-established MLIPs in accuracy at a fraction of their computational cost, enabling long-timescale molecular dynamics simulations.
The resulting simulations reveal thermally activated reorientation of substitutional nitrogen, as well as distinct defect mobilities that govern vacancy capture and defect recombination.
Our findings establish physical fidelity as a critical criterion for defect modeling, demonstrating how accurate and efficient MLIPs bridge reliable defect energetics with long-timescale dynamics.
\end{abstract}

\begin{document}

\raggedbottom   
\maketitle


In wide-bandgap semiconductors, certain point defects exhibit remarkable optical and spin properties that underpin emerging quantum technologies~\cite{fang2026towards,awschalom2018quantum,ivady2026defects}.
A notable example is the nitrogen-vacancy (NV) center in diamond, whose long spin coherence times and optical addressability at room temperature enable applications in quantum sensing and quantum information processing~\cite{ashfold2020nitrogen,doherty2013nitrogen}.
NV centers are typically created by introducing vacancies into nitrogen-containing diamond through irradiation or implantation, followed by thermal annealing, during which mobile vacancies (\V) migrate and are captured by substitutional nitrogen (\Ns)~\cite{deak2014formation,onoda2017diffusion}.
However, thermal annealing can also promote the formation of other defect complexes, including vacancy clusters~\cite{dickmann2026defect}, A centers (N$_2$)~\cite{jones2015diffusion}, nitrogen-vacancy-nitrogen (N$_2$V) centers~\cite{johnson2025nitrogen}, and larger nitrogen aggregates~\cite{davies1970aggregation}.
Which of these competing pathways dominates also depends on the relative mobilities and interactions of elementary defects, including carbon self-interstitials (\Ci) and nitrogen interstitials (\Ni)~\cite{ashfold2020nitrogen,jones2015diffusion}.

At the atomic scale, these processes involve complex potential energy landscapes, where multiple local minima complicate the identification of lowest-energy defect structures, while energy barriers govern transformation pathways and rates.
Identifying the global energy minimum can be challenging even for relatively simple defects such as vacancies and di-interstitials, as conventional geometry optimization may converge to metastable configurations~\cite{liu2026cation, chang_2026_arxiv}.
Although quantum-mechanical density functional theory (DFT) calculations provide a reasonable description of these energy landscapes, the extensive configurational sampling needed to identify stable structures and the long simulation times required to capture defect dynamics remain computationally prohibitive~\cite{ivady2018first,gali2019ab}.
Machine-learned interatomic potentials (MLIPs) offer a route to overcoming these limitations, approaching DFT accuracy at a fraction of the computational cost, making it computationally feasible to extensively explore the defect configuration space in large systems and long times at finite temperatures.
Achieving reliable predictions for defects, however, often requires dedicated training data covering local distortions, metastable configurations, and transition states that are poorly represented in conventional bulk-derived datasets.
Trained on such data, defect-specific MLIPs have enabled the discovery of promising interstitial-aggregate color centers~\cite{chang_2026_arxiv},
revealed the mechanisms of platelet and dislocation-loop formation~\cite{chang2026ginzburg}, 
elucidated the formation mechanisms of di-interstitial defects~\cite{huang2026machine}, 
and facilitated simulations of recombination between NV centers and carbon interstitials~\cite{chen2025simulating}.

MLIPs exhibit distinct trade-offs between accuracy and computational efficiency.
Computationally efficient models, such as NEP~\cite{song2024general,xu2025gpumd}, enable molecular dynamics (MD) simulations of millions of atoms over nanosecond timescales;
whereas more computationally demanding frameworks, such as MACE~\cite{batatia2206mace}, GRACE~\cite{PhysRevX.14.021036}, and MatterSim~\cite{yang2024mattersim}, offer higher accuracy in resolving subtle energy differences and local structural rearrangements.
Yet accurately modeling defect formation and evolution requires both capabilities, motivating the development of frameworks such as MIRAP~\cite{mirap}, which aims to combine high accuracy with computational efficiency.
Beyond model architecture, the availability of representative training data remains a major challenge, particularly for defects involving complex local distortions and symmetry breaking~\cite{mosquera2024machine,mosquera2025point,wang2026multifidelity}.
To address this challenge, pretrained foundation models offer a route to reducing system-specific data requirements by leveraging knowledge acquired from large and diverse atomic datasets~\cite{hanseroth2026universal,berger2025screening}.
These models can be applied directly in a zero-shot setting or further adapted to specific applications through fine-tuning~\cite{angeletti2025hydrogen,liu2026fine}.
For defect modeling, key questions therefore concern how reliably pretrained models describe defect energetics and dynamics, to what extent fine-tuning reduces the need for defect-specific training data, and whether conventional energy and force errors adequately reflect the physical fidelity of MLIPs.

In this work, we construct a comprehensive dataset of substitutional, interstitial, and vacancy-related nitrogen defects in diamond and systematically benchmark MLIPs across three training strategies: training from scratch, fine-tuning pretrained foundation models, and zero-shot prediction.
Beyond energy and force prediction errors, we evaluate the physical fidelity of these models in describing defect geometries, high-temperature defect dynamics, and migration pathways, with particular emphasis on capturing the subtle symmetry-breaking distortion of \Ns.
To understand the origin of the differences between models, we further examine how distinct training strategies encode local environments of the N atom in the learned representations.
Finally, leveraging the accuracy and computational efficiency of MIRAP, we investigate the thermally activated reorientation of \Ns and the competing migration of vacancies and interstitials, revealing the mechanisms governing defect recombination and NV center formation.


\section*{Results}

\subsection*{MLIP development}

\subsubsection*{MLIP training} 

We first constructed a dataset of nitrogen-related defects in diamond and then combined it with our previously published carbon-interstitial dataset~\cite{chang_2026_arxiv}, giving 3,873 frames of \Ns-, \Ni-, \Ci-, and \V-related defects (Supplementary Note~1).
Of these configurations, 99.3\% contain defects, while the remainder represent pristine diamond.
We evaluated five MLIP frameworks: NEP, MIRAP, MACE, MatterSim, and GRACE.
While the first two were only trained from scratch, the latter three were evaluated under three strategies: training from scratch, fine-tuning pretrained foundation models on our dataset (labeled by -FT), and zero-shot foundation models. 
The pretrained models used were MACE-MP-0b3 medium~\cite{batatia2023foundation}, MatterSim-v1.0.0-1M~\cite{yang2024mattersim}, and GRACE-2L-OMAT-medium-ft-AM~\cite{lysogorskiy2025grace}.
The training settings and computational costs of all models are summarized in Supplementary Note~2.1.
MIRAP (XL tier) and NEP (\emph{via} TorchNEP~\cite{wu2026torchnep} rather than the original implementation~\cite{song2024general}) each required only about 1~GPU hour (on a GH200 and a V100, respectively), whereas MACE, MatterSim, and GRACE, including their fine-tuned variants, required 35--177~GPU hours (Table~S4).

\begin{figure}[h!]
    \centering
    \includegraphics[width=1\linewidth]{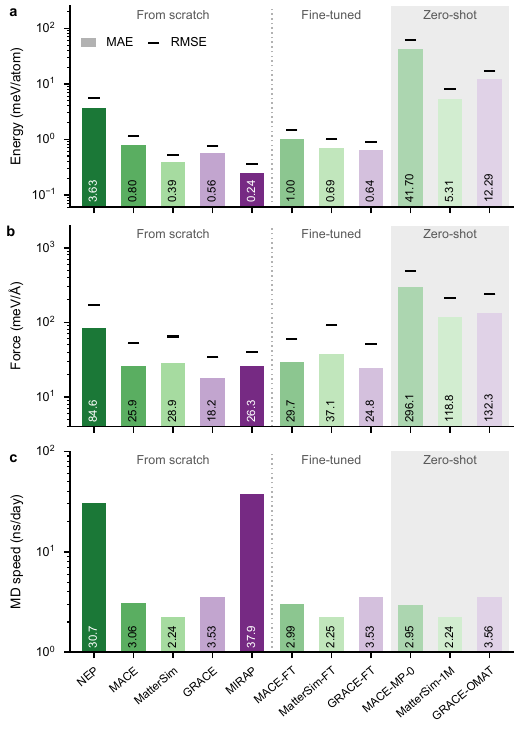}
    \caption{\textbf{Training accuracy and MD simulation efficiency of different MLIPs.}
    Mean absolute training errors (MAEs, bars, with values indicated inside) and root-mean-square errors (RMSEs, black ticks) in panel \textbf{a} (energies per atom) and panel \textbf{b} (force components) relative to DFT reference values, evaluated over all 3,873 training structures. 
    For the zero-shot models, constant element-specific reference energies were subtracted before calculating the energy errors. 
    Panel \textbf{c} shows MD simulation throughput for a system containing 1,000 atoms on an NVIDIA H200 GPU.}
    \label{fig:fig1}
\end{figure}

The training errors and MD simulation speeds of the eleven models are compared in Fig.~\ref{fig:fig1}.
In terms of accuracy, the models fall into three distinct groups (Fig.~\ref{fig:fig1}a-b).
MACE, MatterSim, GRACE, and MIRAP trained from scratch, together with the fine-tuned models, form the most accurate tier, with energy errors at or below 1~meV/atom and the lowest force errors. 
Among them, MIRAP achieves the smallest energy error (0.24~meV/atom) and GRACE the smallest force error (18.2~meV/\AA), with MIRAP comparable to MACE and MatterSim in force accuracy.
NEP occupies an intermediate level, with energy and force errors approximately seven and three times larger, respectively, than those of the high-accuracy models trained from scratch. 
The zero-shot foundation models perform the poorest, even after aligning their energy references with DFT, with MatterSim-1M outperforming GRACE-OMAT and MACE-MP-0 in both energy and force accuracy.
Notably, each fine-tuned model exhibits slightly larger errors than its counterpart trained from scratch, consistent with previous observations~\cite{hanseroth2026data} and suggesting that pretrained representations may constrain the achievable accuracy when sufficient defect-specific data are available.

The models also differ markedly in MD simulation speed, benchmarked on a 1,000-atom pristine diamond system using a single NVIDIA H200 GPU (Fig.~\ref{fig:fig1}c). 
NEP simulations were performed with GPUMD~\cite{xu2025gpumd}, whereas all other models were evaluated with LAMMPS~\cite{thompson2022lammps}.
NEP and MIRAP achieve 31--38~ns/day, approximately an order of magnitude faster than MACE, MatterSim, and GRACE (2--4~ns/day). 
For the latter three frameworks, the speed does not depend on the training strategy, because the from-scratch, fine-tuned, and zero-shot models share the same architecture.
The high throughput of NEP and MIRAP enables routine MD simulations spanning tens to hundreds of nanoseconds, allowing thermally activated defect migration and formation to be directly investigated at elevated temperatures.
Among the models evaluated, MIRAP thus combines low training errors with high computational efficiency; its physical fidelity is assessed in the following sections.

\subsubsection*{Benefits of fine-tuning}

\begin{figure}[b!]
    \centering
    \includegraphics[width=0.95\linewidth]{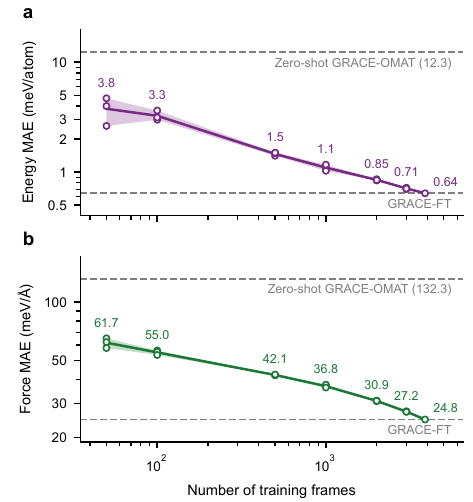}
    \caption{
    \textbf{Prediction accuracy of GRACE-FT versus training dataset size.}
    MAEs are shown in panel \textbf{a} for offset-corrected energies per atom and in panel \textbf{b} for force components relative to DFT, evaluated on the full dataset using GRACE-OMAT fine-tuned on randomly selected training subsets.
    Open circles represent independent random subsets; lines and shaded bands indicate the mean and min--max range, respectively, with mean values labeled.
    }
    \label{fig:fig2}
\end{figure}

A key advantage of fine-tuning foundation models is the reduced need for system-specific training data~\cite{liu2026fine,hanseroth2026universal}.
To assess this data efficiency, we fine-tuned GRACE-OMAT using subsets of 50, 100, 500, 1,000, 2,000, and 3,000 structures from the full training dataset
(without excluding the pristine diamond configurations), following the same settings as GRACE-FT.
For each subset size, three subsets were randomly and independently sampled, and the resulting models were evaluated on the full dataset.
Energy errors are corrected for constant element-specific offsets, which become negligible with 500 or more training structures (uncorrected results in Fig.~S2).
As shown in Fig.~\ref{fig:fig2}, both energy and force errors decrease steadily with increasing training set size, indicating continued benefits from additional training data.
Remarkably, fine-tuning on only 50 structures (less than 1.3\% of the dataset) reduces both MAEs by more than half relative to zero-shot GRACE, reaching 3.8~meV/atom and 61.7~meV/\AA\ for energy and force, respectively.
Beyond this initial gain, further improvements are more gradual: with 1,000 structures, the energy and force errors remain approximately 1.7 and 1.5 times those of GRACE-FT trained on the full dataset, respectively.
Even with 3,000 structures (77\% of the dataset), neither error reaches the full-data GRACE-FT level. 
This is partly due to the difference between training and generalization errors: the full-data value is a pure training-set error, whereas 873 of the evaluated structures are unseen by the 3,000-structure models.

These results highlight both the benefits and limitations of fine-tuning foundation models for defect systems.
Fine-tuning with a small number of defect structures substantially improves zero-shot predictions, but achieving high accuracy still requires extensive defect-specific data, at which point training from scratch may yield slightly better accuracy.
Such stringent accuracy requirements are particularly relevant to defect kinetics, where small energy errors can lead to substantial uncertainties in predicted migration rates.
These errors may originate from a few defect atoms and be masked by averaging over large supercells.
If an error of 1~meV/atom in a 512-atom supercell (0.5~eV) were to affect an activation barrier, the predicted hopping rate could differ by more than two orders of magnitude at 1200~K.
Given the high DFT cost of generating reference data for large defect supercells, these accuracy requirements may substantially limit the practical data savings offered by fine-tuning for defect kinetics.
Although our data-efficiency analysis was restricted to GRACE, similar challenges may arise for MACE and MatterSim.

\subsection*{MLIP validation}

\subsubsection*{Validation of defect energetics}

\begin{figure*}[h!]
    \centering
    \includegraphics[width=1\linewidth]{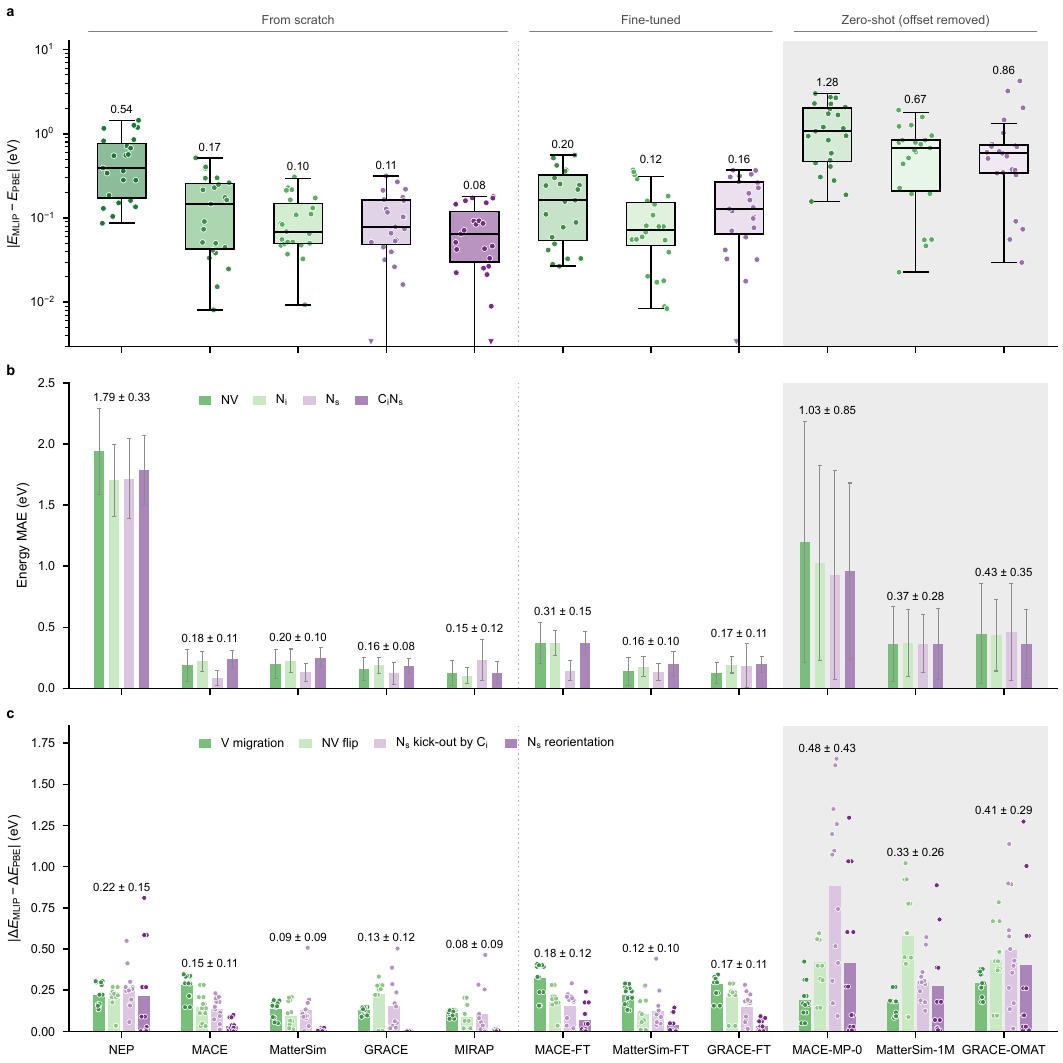}
    \caption{
    \textbf{Validation of the MLIPs against DFT for defect energetics, high-temperature configurations and minimum-energy paths.}
    \textbf{a}, Absolute total-energy errors, $|E_\mathrm{MLIP}-E_\mathrm{DFT}|$, for 23 static defect configurations in $3\times3\times3$ supercells.
    Boxes show the median and interquartile range, whiskers extend to 1.5 times the interquartile range, and points represent individual configurations. Errors below $10^{-3}$~eV are shown as triangles. 
    The MAEs quoted in the text are means over all configurations.
    \textbf{b}, Energy errors for configurations sampled from high-temperature MD trajectories in $4\times4\times4$ supercells, evaluated against single-point DFT calculations. Error bars indicate standard deviations across sampled frames.
    For zero-shot models, constant energy offsets are removed per atom in \textbf{a} and per trajectory in \textbf{b}.
    \textbf{c}, Errors along the four representative minimum-energy paths in $4\times4\times4$ supercells, $|\Delta E_\mathrm{MLIP}-\Delta E_\mathrm{DFT}|$, where $\Delta E$ is the energy of each image relative to the initial state of the DFT CI-NEB path. Bars show the mean over the intermediate images of each path, and points represent individual images.
    }
    \label{fig:fig3}
\end{figure*}

Training errors alone do not show how well the models describe defect energetics.
We therefore benchmark the MLIPs against DFT across three complementary aspects: static defect configurations (Fig.~\ref{fig:fig3}a), high-temperature MD configurations (Fig.~\ref{fig:fig3}b), and defect migration and reorientation pathways (Fig.~\ref{fig:fig3}c); 
details of the three benchmarks are given in Supplementary Note~2. 
The first benchmark comprises 23 defect structures, covering \Ns-, \Ni-, \Ci-, and \V-related defects in diamond, both with and without nitrogen.
The second consists of configurations sampled from 2~ns MD trajectories at 3000~K, capturing the dynamics of NV, \Ni, and \Ns defects, as well as the \Ci-induced kick-out of \Ns. 
For each trajectory, 50 frames were selected for single-point DFT calculations to validate the MLIP energy predictions.
The third examines four representative minimum-energy paths: 
vacancy migration in otherwise pristine diamond, 
nitrogen--vacancy exchange within an NV center (NV flip), 
the kick-out of substitutional nitrogen by a neighboring $\langle001\rangle$-split carbon interstitial, 
and the reorientation of \Ns between equivalent $C_{3v}$ configurations.
None of the configurations along these paths were directly included in training. 
The same or closely related processes are, however, represented in the training set by GRACE-generated paths in 216-atom cells (Table S1), and the high-temperature trajectories of the second benchmark were generated with the from-scratch GRACE model (Supplementary Note 2.4). 
Thus, the three benchmarks test reproduction and transfer between related configurations rather than prediction of unseen defect processes.

The static and high-temperature benchmarks in Fig.~\ref{fig:fig3}a-b reveal marked differences in energy prediction accuracy across MLIPs and training strategies.
Among models trained from scratch, MIRAP achieves the lowest MAEs of 0.08 and 0.15~eV in the two tests, respectively, 
while MACE, MatterSim, and GRACE also exhibit low errors, ranging from 0.10 to 0.17~eV and from 0.16 to 0.20~eV.
In contrast, NEP exhibits substantially larger errors of 0.54 and 1.79~eV, despite being trained on the same dataset.
Turning to the foundation models, fine-tuning provides no systematic improvement over training from scratch, consistent with the training results in Fig.~\ref{fig:fig1}.
Among the fine-tuned models, MatterSim-FT and GRACE-FT outperform MACE-FT, a trend also observed in zero-shot predictions.
Nevertheless, zero-shot MAEs remain substantially higher than those of the trained models, ranging from 0.67 to 1.28~eV for static configurations and from 0.37 to 1.03~eV for high-temperature configurations.
These substantial errors suggest that zero-shot models cannot faithfully reproduce the underlying potential energy landscape, potentially compromising the reliability of MD simulations.

The four minimum-energy paths in Fig.~\ref{fig:fig3}c, obtained from climbing-image nudged elastic band (CI-NEB) calculations, directly probe the energy landscapes connecting different defect configurations. 
DFT calculations give energy barriers of 2.83, 4.58, 0.67, and 0.71~eV for vacancy migration, NV flip, \Ns kick-out, and \Ns reorientation, respectively.
The complete energy profiles and barriers predicted by all models are provided in Fig.~S3 and Table~S7.
Single-point evaluations on the DFT CI-NEB images show that both models trained from scratch and fine-tuned models reproduce the reference energy profiles with MAEs below 0.35~eV per image.
MIRAP achieves the lowest errors on three of the four paths, with an overall MAE of just 0.08~eV.
In contrast, the zero-shot foundation models struggle to reproduce the nitrogen-related energy profiles, underestimating the NV flip barrier (4.58~eV) by up to 1~eV. 
More strikingly, none of these zero-shot models capture the \Ns reorientation barrier along the DFT path, despite the transition involving only subtle changes in local N--C bonding.
NEP likewise fails to reproduce this barrier, consistent with its inability to stabilize the $C_{3v}$ minimum discussed below.

\begin{figure*}[t!]
    \centering
    \includegraphics[width=1\linewidth]{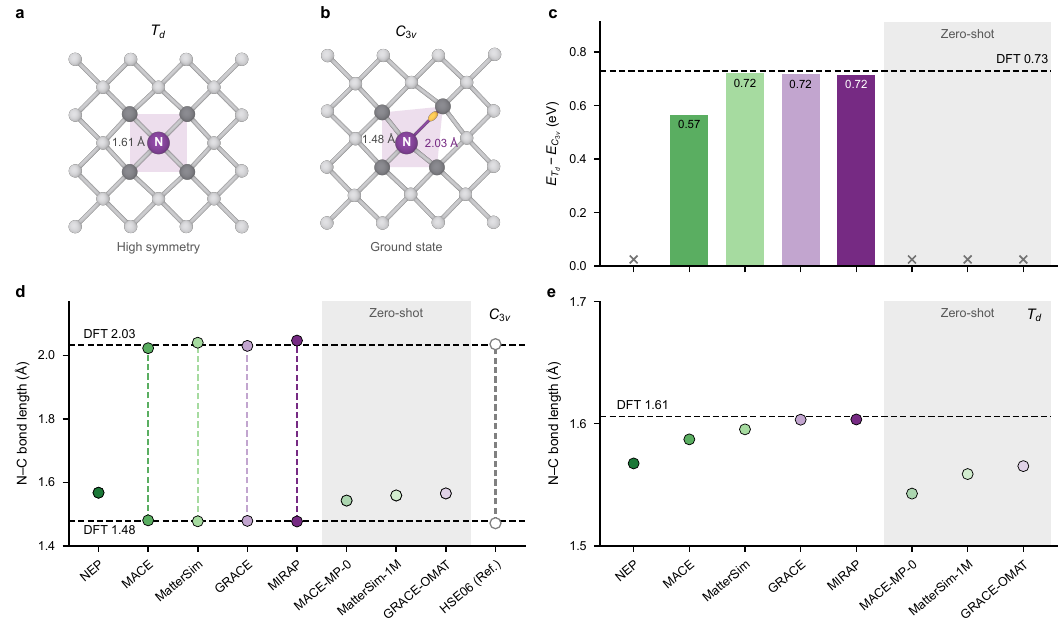}
    \caption{%
    \textbf{Off-center distortion of substitutional nitrogen (\Ns) in diamond.}
    \textbf{a}, \textbf{b}, Schematics of \Ns in the $T_d$ and $C_{3v}$ configurations in a $4\times4\times4$ supercell, viewed along [001].
    N is shown in purple and its four nearest C neighbors in dark gray; the shaded quadrilateral represents the projected NC$_4$ tetrahedron.
    In $C_{3v}$, one N--C bond elongates to 2.03~\AA, leaving a dangling bond on the corresponding C atom (orange).
    \textbf{c}, $E_{T_d}-E_{C_{3v}}$ from the MLIP-relaxed minima; crosses mark models without a $C_{3v}$ minimum.
    \textbf{d}, \textbf{e}, N--C bond lengths of the $C_{3v}$ minimum and the symmetry-constrained $T_d$ configuration (four equal bonds).
    In \textbf{d}, the lower and upper markers of each model give the three shortened bonds and the elongated bond, respectively; the vertical dashed line joining them is a guide to the eye.
    The HSE06 values of Ref.~\citenum{smp1-21fs} are scaled to the DFT lattice constant.
    Horizontal dashed black lines, DFT; gray band, zero-shot foundation models.}
    \label{fig:fig4}
\end{figure*}

\subsubsection*{Validation of subtle distortion of \Ns} 

In the neutral charge state, \Ns distorts from the ideal $T_d$ substitutional configuration (Fig.~\ref{fig:fig4}a) to a $C_{3v}$ ground state with one elongated N--C bond (Fig.~\ref{fig:fig4}b). 
Because the ground state is orbitally non-degenerate ($A_1$)~\cite{deak2014formation}, this subtle off-center distortion is commonly described as a pseudo-Jahn--Teller (chemical rebonding) effect rather than a first-order Jahn--Teller instability~\cite{Bersuker2013-ki}.
The PBE-relaxed $C_{3v}$ configuration exhibits one long N--C bond of 2.03~\AA\ and three short bonds of 1.48~\AA, consistent with the reported HSE06 results~\cite{smp1-21fs} after rescaling to the PBE lattice constant.
At the spin-polarized DFT level, the $T_d$ configuration lies 0.73~eV above the $C_{3v}$ ground state (Table~S9). 

The ability to reproduce the $C_{3v}$ energy minimum provides a particularly stringent test of the MLIPs. 
For each MLIP, we optimized the $C_{3v}$ and $T_d$ configurations separately, starting from the corresponding DFT geometries, and compared the resulting bond lengths and $E_{T_d}-E_{C_{3v}}$ with DFT (Fig.~\ref{fig:fig4}c--e).
None of the three zero-shot foundation models preserves the distorted configuration: their $C_{3v}$ optimization instead converges to structures with four nearly equivalent N--C bonds. 
NEP exhibits the same behavior, despite being trained on the same dataset as the other models trained from scratch. 
MACE stabilizes the $C_{3v}$ configuration with a nearly correct elongated bond (2.02~\AA) but underestimates the distortion energy (0.57~eV).
In contrast, MatterSim, GRACE, and MIRAP accurately reproduce the DFT bond lengths, all predicting a distortion energy of 0.72~eV.
Even for the high-symmetry $T_d$ configuration, where all four N--C bonds are equivalent, DFT predicts a bond length of 1.61~\AA, longer than the bulk diamond C--C bond (Fig.~\ref{fig:fig4}e). 
While GRACE and MIRAP closely reproduce this value, the zero-shot foundation models exhibit bond-length errors reaching approximately 0.06~\AA. 
The deviations observed even in a highly symmetric local environment highlight the limitations of foundation models in zero-shot settings and raise questions about their reliability for defect analysis.

\smallskip
Together, the training results (Figs.~\ref{fig:fig1} and \ref{fig:fig2}) and the benchmarks presented above (Figs.~\ref{fig:fig3} and \ref{fig:fig4}) demonstrate the clear advantages of defect-specific training over the zero-shot application of foundation models and highlight three key findings.
First, both the choice of foundation model and the model architecture play critical roles in determining the accuracy of defect-specific MLIPs.
In particular, MatterSim-1M appears to offer a more favorable starting point for fine-tuning, at least for diamond, consistent with the findings of Ref.~\citenum{sharma2025accelerating}.
Second, when sufficient defect-specific training data are available, fine-tuning provides no consistent advantage over training from scratch, suggesting that pretrained representations may limit the accuracy achievable through further adaptation.
Third, the recently developed MIRAP framework consistently matches or outperforms established high-accuracy models, including MACE, GRACE, and MatterSim, across the defect configurations examined here.
These findings position MIRAP as a promising framework that combines accurate descriptions of complex defect energy landscapes with the computational efficiency required for large-scale MD simulations.

\subsection*{What MLIPs learn: a representation analysis}

Nitrogen atoms account for less than 1\% of the atoms in the training dataset, as is typical of dilute dopants, making the treatment of such under-represented elements particularly important for accurate defect modeling.
In MACE, MatterSim, and GRACE, chemical identity is introduced through learned elemental embeddings and integrated with local geometric information during feature construction and message passing~\cite{batatia2206mace,yang2024mattersim,lysogorskiy2025grace}.
By contrast, MIRAP (XL variant used here) constructs local descriptors from element-shared radial functions modulated solely by neighboring species, with additional element-specific biases in the message layer.
The central species enters directly only through the fitting network and indirectly through neighboring features~\cite{mirap}.
This design allows radial functions learned predominantly from abundant C--C pairs to be reused for the much rarer C--N and N--N pairs.
Here, an atomic representation refers to the feature vector entering the energy readout.
Unlike fixed descriptors~\cite{bartok2013representing,drautz2019atomic}, which depend solely on the local atomic structure, these learned representations depend on the trained model parameters and can therefore differ between models of the same architecture trained on different data~\cite{li2026platonic,chorna2026comparing}.
We extract these representations for 118,597 atoms from the training dataset (Methods) and restrict comparisons to models sharing the \emph{same architecture}.
The following analysis focuses on how training strategies shape the representations of MACE, MatterSim, and GRACE, and whether MIRAP's element-shared architecture enables geometric information learned from C environments to transfer to N.

\subsubsection*{From zero-shot to from-scratch models}

\begin{figure*}[htb!]
    \centering
    \includegraphics[width=1\linewidth]{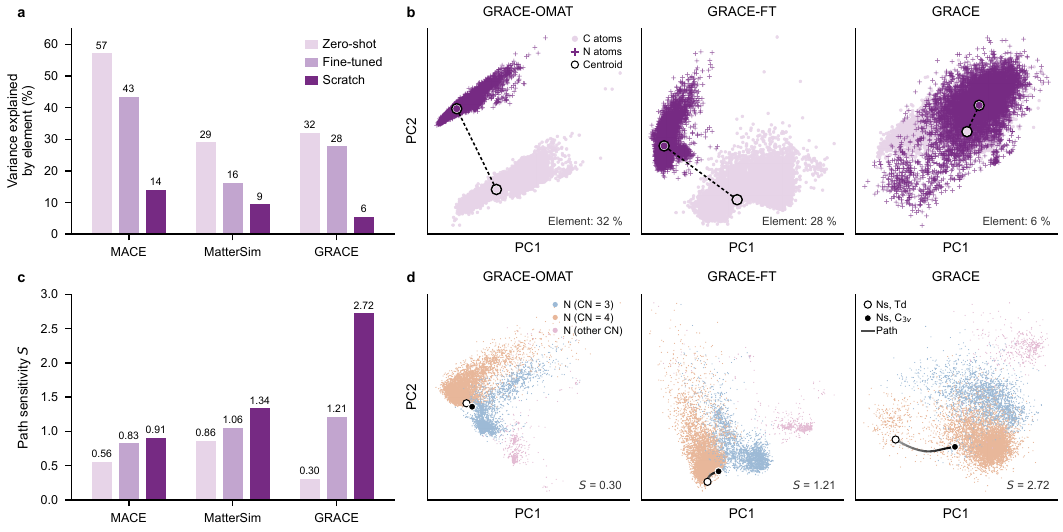}
    \caption{
    \textbf{Training strategy shapes the element dependence and structural sensitivity of learned representations in MACE, MatterSim and GRACE.}
    \textbf{a}, Share of the representation variance explained by the element for the zero-shot, fine-tuned and from-scratch models of each architecture.
    \textbf{b}, PCA projections of GRACE-OMAT, GRACE-FT, and GRACE representations, showing C and N atoms and their centroids (open circles). 
    \textbf{c}, 
    Path sensitivity $S$ of N representations along the $T_d \rightarrow C_{3v}$ transition of \Ns, normalized by the distance between the centroids of four- and three-coordinated N atoms.
    \textbf{d}, The $T_d \rightarrow C_{3v}$ path projected onto the PCA space of the training-set N atoms, colored by coordination number (CN).
    }
    \label{fig:fig5}
\end{figure*}
%
For MACE, MatterSim, and GRACE, we first quantify how strongly the representations depend on chemical identity, using the fraction of variance explained by elemental identity, $\eta^2$, with higher values indicating stronger element-dependent separation (Methods).
As shown in Fig.~\ref{fig:fig5}a, $\eta^2$ consistently decreases from zero-shot to fine-tuned and then to models trained from scratch across all three architectures.
This trend is further illustrated by the principal component analysis (PCA) in Fig.~\ref{fig:fig5}b, where GRACE-OMAT and GRACE-FT exhibit distinct clusters of C and N atoms, whereas the N representations largely overlap with those of C in GRACE trained from scratch.
Similar patterns are observed for MACE and MatterSim (Fig.~S5).
These results suggest that foundation models retain a strong element-dependent organization inherited from broad pretraining, even after fine-tuning, whereas training from scratch on C--N environments produces representations less dominated by elemental identity and potentially more sensitive to local atomic structure.

A more stringent test is whether the learned representations can distinguish the subtle off-center distortion of \Ns; here we focus on the N atom itself rather than its neighboring C atoms.
In the $C_{3v}$ configuration, the elongated N--C bond exceeds the bonding cutoff of 1.85~\AA, effectively reducing the N coordination number from four to three.
To quantify the sensitivity of the N representation to this distortion, we define a normalized path sensitivity, $S$, as the distance between the N representations at the $T_d$ and $C_{3v}$ endpoints, normalized by the distance between the mean representations of three- and four-coordinated N atoms in the training dataset (Methods).
A larger $S$ indicates a stronger representation change in response to the distortion.
Across all three architectures, $S$ increases from zero-shot to fine-tuned and then to models trained from scratch (Fig.~\ref{fig:fig5}c).
Consistently, the PCA projections of GRACE show increasing separation between the $T_d$ and $C_{3v}$ configurations, from nearly overlapping in GRACE-OMAT to moderately separated in GRACE-FT and clearly separated in the model trained from scratch, relative to the distribution of training-set N atoms (Fig.~\ref{fig:fig5}d; Fig.~S6 for MACE and MatterSim). 
Although the energy difference between these configurations also depends on the neighboring C atoms, the weak response of the N representation in zero-shot models is consistent with their failure to reproduce the $C_{3v}$ energy minimum (Fig.~\ref{fig:fig4}c). 
Together with the elemental variance analysis, these findings suggest that defect-specific training enhances the sensitivity of learned representations to local structural distortions, whereas fine-tuning only partially achieves this adaptation.


\subsubsection*{Cross-element transfer in MIRAP}
\begin{figure*}[htb!]
    \centering
    \includegraphics[width=1\linewidth]{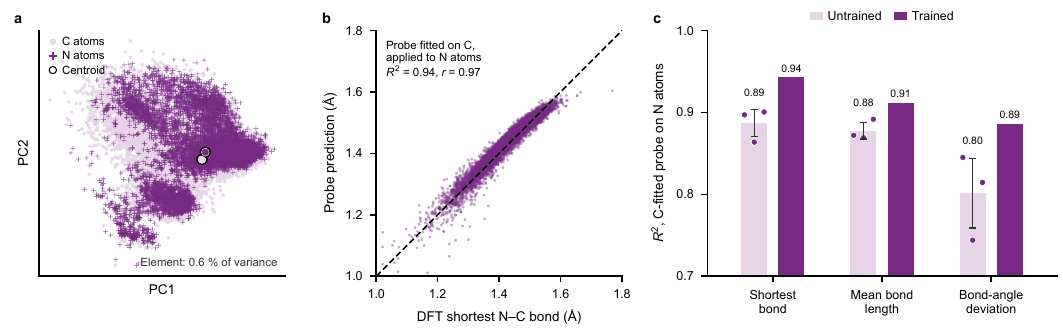}
    \caption{
    \textbf{MIRAP encodes C and N environments in a shared geometric representation.}
    \textbf{a}, PCA of MIRAP atomic representations, showing C and N atoms and their centroids. 
    \textbf{b}, Shortest N--C bond lengths predicted by a linear probe trained exclusively on C atoms, compared with reference values from the training structures. 
    The dashed line indicates perfect agreement.
    \textbf{c}, Cross-element prediction accuracy ($R^2$) of C-trained linear probes for three geometric properties: shortest bond length, mean bond length, and bond-angle deviation. 
    Results compare trained MIRAP with randomly initialized, untrained models. 
    For untrained models, error bars indicate the standard deviation across three random seeds, while individual points show the results from each seed.
    }
    \label{fig:fig6}
\end{figure*}

Turning to MIRAP, which combines high accuracy with computational efficiency, we examine whether its element-shared design is reflected in the learned atomic representations and helps explain its strong performance.
As expected, elemental identity accounts for only 0.6\% of the variance in these representations, while C and N atoms largely overlap in the PCA projection in Fig.~\ref{fig:fig6}a, with nearly identical centroids.
However, this weak element dependence alone does not establish whether the model encodes local C and N environments in a transferable manner. 
To assess this, we trained a linear probe to predict the shortest bond length from atomic representations using only C atoms, and then applied it to N atoms without refitting (Methods).
The probe achieves an $R^2$ of 0.94 for the shortest N--C bond lengths, as illustrated in Fig.~\ref{fig:fig6}b, demonstrating that bond-length information can be extracted from C and N representations using the same linear mapping.

To distinguish the contributions of architecture and training to cross-element transferability, we repeated the linear-probe analysis using untrained MIRAP models, which share the same architecture as the trained model but retain randomly initialized parameters without any optimization. 
We also extended the analysis to two additional geometric properties: the mean bond length and the deviation of bond angles from the ideal tetrahedral angle (Fig.~\ref{fig:fig6}c; Methods).
Remarkably, even without training, the C-trained probes achieve $R^2$ values of 0.80--0.89 when applied to N atoms, indicating that MIRAP supports substantial cross-element transfer of geometric information through its architecture alone.
This behavior is consistent with the architecture: the local descriptor of an atom does not depend on its own element, and the radial functions are shared by all elements, with modulation by the neighbor's element that is small at initialization.
Training further improves the predictions across all three properties, increasing $R^2$ to 0.89--0.94, with the largest improvement observed for bond-angle deviations.
These findings suggest that MIRAP provides a shared representation of local C and N geometries, supported by its architecture and further refined through training. 
Such a representation may facilitate the transfer of geometric information from abundant C environments to less frequently sampled N environments, thereby contributing to MIRAP's high accuracy for nitrogen-related defects.
This type of architectural design is gaining traction, as exemplified by high-accuracy DPA4C framework~\cite{li2026dpa4c}, and may offer a promising strategy for modeling dilute defects in other materials.

\subsection*{Defect kinetics}

Having established MIRAP's accuracy and computational efficiency and gained insight into the origins of its accuracy, we employ it to investigate two kinetic processes relevant to the formation of nitrogen-related defects.
\Ns, a major source of magnetic noise affecting NV spin coherence~\cite{park2022decoherence,barry2020sensitivity}, undergoes thermally activated reorientation among its distorted $C_{3v}$ configurations.
The migration and recombination of vacancies and interstitials, in turn, govern the evolution of irradiation-induced defects during annealing and the availability of vacancies for NV-center formation.

\subsubsection*{Reorientation of \Ns}

\begin{figure*}[h!]
    \centering
    \includegraphics[width=0.8\linewidth]{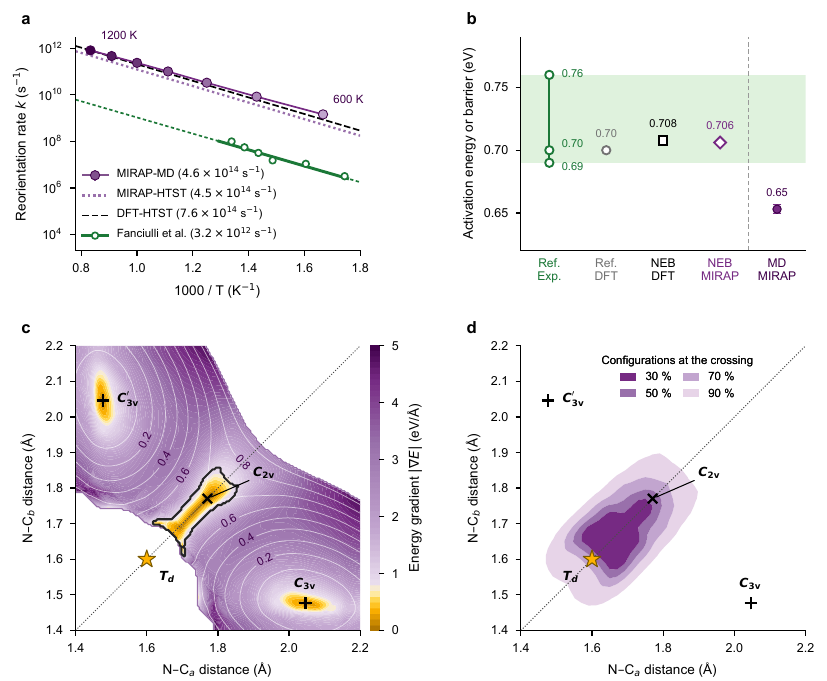}   
    \caption{\textbf{Reorientation kinetics and energy landscape of \Ns.}
    \textbf{a}, Arrhenius plot of reorientation rates from MIRAP-driven MD and ESR measurements (digitized from Ref.~\citenum{FANCIULLI199627}).
    The solid and dashed green lines show the Arrhenius fit to ESR data at 573--773~K and its extrapolation, respectively.
    The dotted purple and dashed black lines show the HTST rates from MIRAP and DFT, respectively (Methods).
    Each MD point is averaged over five independent 20~ns trajectories.
    \textbf{b}, Activation energies from ESR experiments~\cite{FANCIULLI199627,PhysRevLett.47.954} and MIRAP-driven MD, compared with barriers from DFT~\cite{breuer1996energy} and DFT and MIRAP NEB calculations.
    The shaded band marks the experimental range.
    \textbf{c}, Energy gradient magnitude, $|\nabla E|$, as a function of the two exchanging N--C bond lengths, N--C$_a$ and N--C$_b$, with all other coordinates relaxed.
    Labeled contours show energies (eV) relative to the $C_{3v}$ configuration.
    The black outline marks the region within 25~meV of the saddle-point energy and with $|\nabla E| \leq 1$~eV\,\AA$^{-1}$.
    The blank lower-left region, where one of the other two N--C bonds becomes the elongated bond upon relaxation, is not shown.
    \textbf{d}, Distribution of configurations sampled near the transition between two $C_{3v}$ orientations during MD at 800~K (Methods).
    Shaded regions enclose 30, 50, 70, and 90\% of the sampled configurations.
    }
    \label{fig:fig7}
\end{figure*}

The reorientation kinetics of \Ns exhibit distinct temperature-dependent behavior.
At low temperatures (78--200~K), the reorientation rate deviates markedly from Arrhenius behavior, a phenomenon attributed to tunneling between thermally excited vibrational states~\cite{PhysRevLett.47.954}.
At higher temperatures, ESR measurements reveal Arrhenius behavior with activation energies of 0.69--0.76~eV~\cite{FANCIULLI199627,PhysRevLett.47.954}, in good agreement with the DFT-predicted barrier of 0.7~eV~\cite{breuer1996energy}.
To gain atomistic insight into the reorientation kinetics, we performed MIRAP-driven MD simulations over a temperature range of 600--1200~K, given its low
reorientation barrier.
Five independent 20~ns trajectories were generated at each
temperature.
The total number of reorientation events over the five replicas increases from 144 at 600~K to approximately $8\times10^4$ at 1200~K (Fig.~S7 gives the numbers per replica).
The resulting reorientation rates exhibit Arrhenius behavior across the simulated temperature range (Fig.~\ref{fig:fig7}a), yielding an activation energy of 0.653~eV.
This value is slightly lower than the MIRAP and DFT NEB barriers of 0.706 and 0.708~eV, respectively, both of which agree well with experimental estimates (Fig.~\ref{fig:fig7}b).
This small discrepancy may arise from finite-temperature effects in the MD simulations.

The reorientation rate depends not only on the barrier height but also on the shape of the potential energy surface near the saddle point.
Each reorientation event follows a $C_{3v}$--$C_{2v}$--$C_{3v}'$ (reoriented) transition, during which the elongated N--C bond switches from one neighboring C atom to another.
At the $C_{2v}$ saddle point, the breaking and forming N--C bonds become equal in length, both measuring 1.77~\AA\ in MIRAP (1.70~\AA\ in DFT; Table~S9). 
The $T_d$ configuration, with four equal N--C bonds, is only slightly higher in energy than the $C_{2v}$ saddle point, by 10~meV for MIRAP and 22~meV for DFT  (Table~S9), indicating a relatively flat energy landscape between these configurations.
To characterize this flat region, we mapped the potential energy surface as a function of the two exchanging N--C bond lengths, N--C$_a$ and N--C$_b$, while relaxing all other atomic coordinates.
Figure~\ref{fig:fig7}c shows that the minimum-energy path connecting the two $C_{3v}$ minima crosses the diagonal at the $C_{2v}$ saddle point, while a broad, low-energy-gradient region extends along the diagonal towards $T_d$;
closer to $T_d$, one of the other two N--C bonds becomes the elongated bond upon relaxation, so this part of the map is not shown.
Consequently, the N atom can move towards the $T_d$ configuration with little additional energy cost near the saddle point.
This behavior is also evident in the MD simulations: at 800~K, configurations sampled near the transition region are distributed across the flat energy landscape rather than concentrated around the saddle point, with the 90\% contour encompassing the $T_d$ configuration (Fig.~\ref{fig:fig7}d).
The sampled configurations extend even closer to $T_d$ than the flat region of the 0~K map, as expected at finite temperature: the energy difference between $C_{2v}$ and $T_d$ is well below $k_\mathrm{B}T\approx69$~meV at 800~K, and the other two N--C bonds are not relaxed as in Fig.~\ref{fig:fig7}c.

As shown in Fig.~\ref{fig:fig7}a, the MD reorientation rates are substantially higher than those inferred from ESR measurements, despite the close agreement in activation energies.
Given the small difference in activation energies, this discrepancy is primarily attributed to the Arrhenius prefactors.
To provide an independent estimate, we performed harmonic transition-state theory (HTST) calculations using MIRAP (Methods), yielding a prefactor of $4.5\times10^{14}$~s$^{-1}$, 
close to the MD value of $4.6\times10^{14}$~s$^{-1}$.
A DFT-based HTST estimate gives a comparable prefactor of $7.6\times10^{14}$~s$^{-1}$, confirming that the high prefactor is not an artifact of MIRAP.
The resulting HTST rates also exceed the ESR estimates by approximately two orders of magnitude, as indicated by the dotted and dashed lines in Fig.~\ref{fig:fig7}a.
This agreement suggests that the discrepancy with experiment is not specific to the MD simulations.
In contrast, the experimental prefactors of $3.2\times10^{12}$, $4\times10^{12}$, and $10^{13}$~s$^{-1}$ reported in ESR studies~\cite{FANCIULLI199627} are substantially lower than the theoretical estimates.
These values are also below the characteristic optical phonon frequency of diamond, $\nu_\mathrm{ph}=4.0\times10^{13}$~s$^{-1}$~\cite{solin1970raman}.
Several factors may contribute to this discrepancy.
Unlike MD, which directly tracks atomic reorientation events, ESR measurements infer the rates indirectly from motional narrowing of the hyperfine lines.
In addition, the analysis of Fanciulli et al.~\cite{FANCIULLI199627} was limited to 573--773~K, which may introduce uncertainty in the independently fitted activation energy and prefactor.
Moreover, nearby defects can modify the ESR line shapes; for example, clustered \Ns centers are exchange-coupled and give asymmetric lines~\cite{bussandri2024p1}, an effect absent from our simulations.

\subsubsection*{Defect migration}

\begin{figure*}[htb!]
    \centering
    \includegraphics[width=1\linewidth]{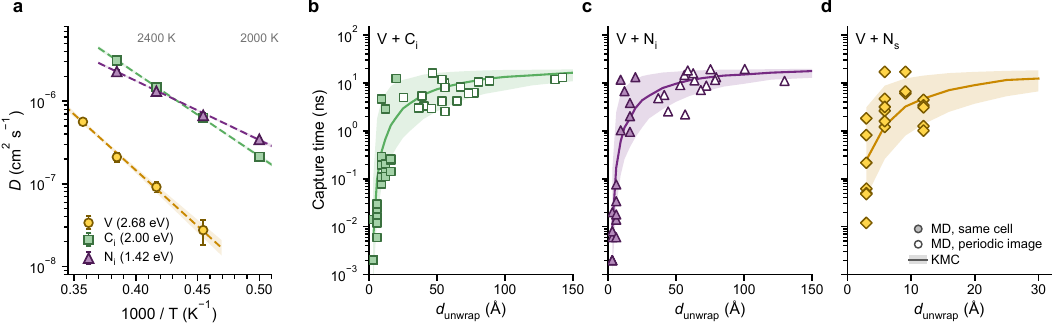}
    \caption{
    \textbf{Defect diffusion and vacancy capture kinetics.}
    \textbf{a}, Diffusion coefficients of \V, \Ci, and \Ni calculated from MIRAP-driven MD simulations at 2000--2600~K for the interstitials and 2200--2800~K for vacancies.
    Error bars indicate standard errors from five independent trajectories; dashed lines and shaded bands represent Arrhenius fits and their one-standard-deviation uncertainties, respectively.
    \textbf{b}--\textbf{d}, Vacancy capture times by \Ci, \Ni, and \Ns as a function of the effective initial separation $d_\mathrm{unwrap}$.
    Filled and open symbols indicate capture by the original vacancy and its periodic images, respectively.
    Lines and shaded bands show the median and 10th--90th percentile range of capture times predicted by KMC simulations of noninteracting random walks in an infinite crystal (Methods).
    }
    \label{fig:fig8}
\end{figure*}

The formation of NV centers involves competition among the migration processes of \Ni, \Ci, and \V, with both \Ni and \Ci adopting the $\langle001\rangle$-split configuration.
To characterize their mobilities, we performed MD simulations at different temperatures and determined the diffusion coefficients of each defect, considering neutral charge states throughout.
As shown in Fig.~\ref{fig:fig8}a, the diffusion coefficients follow Arrhenius behavior, yielding activation energies of 2.68, 2.00, and 1.42~eV for \V, \Ci, and \Ni, respectively.
As tabulated in Table~\ref{tab:migration_barriers}, for \V and \Ci, these values agree reasonably well with the static NEB barriers and previous DFT calculations, although they are somewhat higher than experimental estimates.
For \Ni, the MD-derived activation energy is lower than the NEB barrier of 1.67~eV.
Across the investigated temperature range, both interstitials diffuse roughly an order of magnitude or more faster than vacancies, consistent with previous studies~\cite{luhmann2021charge}. 
The Arrhenius fits of $\mathrm{C_i}$ and $\mathrm{N_i}$ intersect at approximately 2310~K (Fig.~\ref{fig:fig8}): $\mathrm{C_i}$ is the faster interstitial at 3000~K, whereas the extrapolated fits make $\mathrm{N_i}$ faster by one to two orders of magnitude at annealing temperatures (Table~S10).
However, isolated defects can exist in charge states other than neutral~\cite{PhysRevResearch.7.013278,cherati2025mono}, and their migration barriers can vary substantially with charge state, as illustrated by the reported barriers of 2.4 and 0.8~eV for positively and negatively charged \Ni, respectively~\cite{goss2004interstitial}.

\begin{figure*}[t!]
    \centering
    \includegraphics[width=1\linewidth]{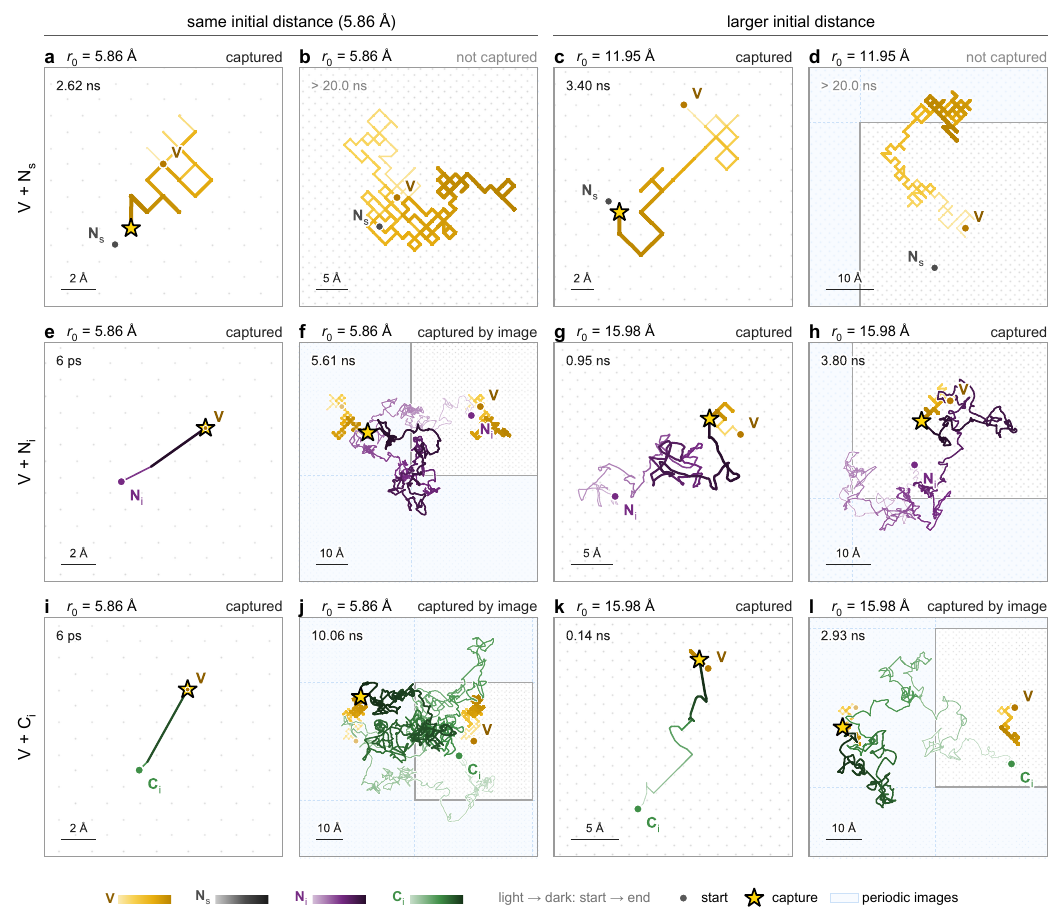}
    \caption{
    \textbf{Stochastic defect diffusion and vacancy capture in diamond.}
    Rows correspond to \V + \Ns, \V + \Ni, and \V + \Ci, respectively.
    The first two columns show independent trajectories at an initial separation of 5.86~\AA, while the last two show trajectories at larger separations of 11.95~\AA\ for \Ns\ and 15.98~\AA\ for \Ni\ and \Ci.
    Trajectories are projected onto the (001) plane and unwrapped across periodic boundaries, with colors darkening over time.
    Filled circles and stars mark the initial positions and capture events, respectively.
    The white square represents the initial simulation cell (43~\AA\ per side), and the shaded regions its periodic images.
    In \textbf{f}, \textbf{j} and \textbf{l}, \Ni\ and \Ci\ recombine with a periodic image of the vacancy.
    }
    \label{fig:fig9}
\end{figure*}

\begin{table}[h]
    \centering
    \caption{\textbf{Migration barriers of \V, \Ci, and \Ni in diamond (eV).}
    Static barriers are obtained from CI-NEB calculations (energy profiles in Fig.~S8), while MD activation energies are determined from Arrhenius fits of defect diffusion coefficients over 2200--2800~K for \V and 2000--2600~K for \Ci and \Ni (Fig.~\ref{fig:fig8}).
    Dashes indicate unavailable values.}
    \label{tab:migration_barriers}
    \footnotesize
    \setlength{\tabcolsep}{4pt}
    \renewcommand{\arraystretch}{1.25}
    \begin{tabular*}{\linewidth}{@{\extracolsep{\fill}}lccc@{}}
        \toprule
        Method & \V & \Ci & \Ni \\
        \midrule
        \multicolumn{4}{@{}l}{\textit{This work}} \\
        DFT-NEB   & 2.83 & 1.87 & 1.67 \\
        MIRAP-NEB & 2.95 & 1.92 & 1.67 \\
        MIRAP-MD  & $2.68\pm0.19$ & $2.00\pm0.06$ & $1.42\pm0.04$ \\
        \midrule
        \multicolumn{4}{@{}l}{\textit{Literature}} \\
        DFT &
        \stk{2.85~\cite{huang2026machine}\\ 2.8~\cite{deak2014formation}} &
        1.84~\cite{huang2026machine} &
        \stk{1.7~\cite{zemla2020electronic}\\ 1.8~\cite{jones2015diffusion}} \\
        \addlinespace[2pt]
        Exp. &
        \stk{$2.3\pm0.3$~\cite{davies1992vacancy}\\ 2.12~\cite{onoda2017diffusion}} &
        $1.68\pm0.15$~\cite{allers1998annealing} &
        -- \\
        \bottomrule
    \end{tabular*}
\end{table}

We next examined how these differences in defect mobility influence vacancy capture by \Ci, \Ni, and \Ns at 3000~K.
MD simulations were performed in a $12\times12\times12$ supercell (4.3~nm per side, 13,824 atoms), with initial vacancy--defect separations ranging from 2.96 to 19.95~\AA.
For each separation, eight independent trajectories were simulated for up to 20~ns.
Due to periodic boundary conditions, some defects recombined with a periodic image of the vacancy rather than the original vacancy, as illustrated in Fig.~S9.
To account for these events, we define an unwrap separation, $d_\mathrm{unwrap}=|\mathbf{r}_0+\mathbf{n}L|$, where $\mathbf{r}_0$ is the initial vacancy--defect vector, $L=4.3$~nm is the cell length, and $\mathbf{n}$ identifies the periodic image involved in capture.
For capture by the original vacancy, $d_\mathrm{unwrap}=r_0$, whereas capture by periodic images corresponds to $d_\mathrm{unwrap}$ values of approximately 25--140~\AA.
To assess the role of diffusion, we additionally performed kinetic Monte Carlo (KMC) simulations of noninteracting random walks in an infinite crystal (Methods; KMC in the same periodic cell as the MD is compared in Fig.~S9), using the diffusion coefficients of \V, \Ci, and \Ni extrapolated to 3000~K from the Arrhenius fits in Fig.~\ref{fig:fig8}a.

As shown in Fig.~\ref{fig:fig8}b--d, capture times generally increase with the effective separation, ranging from a few picoseconds at short distances to several nanoseconds at larger separations, and some trajectories, particularly for \V + \Ns, do not exhibit capture within 20~ns.
Capture is generally fastest for \V + \Ci, followed by \V + \Ni and \V + \Ns, reflecting differences in the mobility of the participating defects.
Despite substantial variations among trajectories at similar separations, the MD capture times, including those of capture by periodic images, largely fall within the 10--90\% range predicted by KMC.
This agreement suggests that vacancy capture is primarily governed by stochastic defect diffusion, with specific defect interactions playing a comparatively minor role in the observed capture times.

To gain atomistic insight into these diffusion-controlled capture processes, we visualized representative defect trajectories in Fig.~\ref{fig:fig9}, with additional examples provided in Supplementary Note~4.3.
The original simulation cell is shown in white, with its surrounding periodic images shaded to distinguish recombination with the original vacancy from that with its periodic images.
For \V + \Ns, nitrogen remains at its substitutional site, so capture depends entirely on vacancy diffusion.
The vacancy undergoes multiple random hops before reaching a nearest-neighbor site of nitrogen, typically over several nanoseconds.
Even at an initial separation of 5.86~\AA, the vacancy may either migrate toward nitrogen and recombine or diffuse away without being captured (Fig.~\ref{fig:fig9}a--b).
Similar variations occur at larger separations (Fig.~\ref{fig:fig9}c,d), highlighting the stochastic nature of vacancy capture.
In contrast, recombination involving \Ni and \Ci is dominated by the rapid diffusion of interstitial atoms, with comparatively limited vacancy migration (Fig.~\ref{fig:fig9}e--l).
Across all simulations, the total path length of the vacancy remains within about 50~nm, whereas \Ni and \Ci travel up to 740~nm within 20~ns, consistent with random-walk diffusion within a factor of two (Fig.~S13).
These values are lower bounds, because hops undone between recorded frames are not counted.
At the shorter initial separation (5.86~\AA), both interstitials can reach the vacancy within a few picoseconds in some trajectories, without any vacancy migration (Fig.~\ref{fig:fig9}e, i).
Even at larger separations, they can migrate over considerable distances and recombine with the vacancy within a few nanoseconds (Fig.~\ref{fig:fig9}g, h, k).
However, some interstitials diffuse across periodic boundaries and recombine with periodic images of the vacancy (Fig.~\ref{fig:fig9}f, j, l).
In a dilute system, these events would instead represent diffusion away from the original vacancy, potentially resulting in much longer recombination times or no recombination.

Together, these results reveal two distinct mechanisms of vacancy capture in diamond.
NV formation through \Ns is limited by slow vacancy diffusion, whereas recombination with \Ni and \Ci is dominated by their much faster interstitial migration.
Beyond defect mobility, successful capture also depends on stochastic diffusion and defect concentration, with random migration sometimes preventing recombination even at short initial separations (Fig.~\ref{fig:fig9}).
Under experimental annealing conditions, a diffusion-limited estimate based on the extrapolated vacancy diffusion coefficient and the capture radius from the KMC simulations yields characteristic vacancy capture times of approximately 1~h at 800~$^\circ$C for 1~ppm nitrogen, decreasing to about 6~min at 10~ppm (Supplementary Note~4.4).
These findings provide an atomistic understanding of the competing defect migration and capture processes that govern NV-center formation during annealing.

\section*{Discussion}

A well-established trade-off in MLIPs is that higher accuracy often comes at the expense of computational efficiency.
In this work, we constructed a comprehensive defect-specific dataset for nitrogen-doped diamond and systematically benchmarked the recently proposed MIRAP framework against established MLIPs across energy and force predictions, defect energetics, high-temperature dynamics, migration pathways, and subtle local distortions.
MIRAP achieves accuracy comparable to that of the best-performing equivariant message-passing models while, for the 1,000-atom cells used here, running as fast as the descriptor-based NEP.
This combination is particularly valuable for defect physics, where rare events demand both accurate energetics and access to extended simulation timescales.
It also holds promise for large-scale simulations of radiation damage and collision cascades in diamond and other materials.

Fine-tuning foundation models substantially improves zero-shot predictions with limited defect-specific data, but offers no consistent advantage over training the same architectures from scratch when the full dataset is used, under the training protocol and benchmarks of this work.
Our representation analysis suggests that fine-tuned models retain element-dependent features inherited from pretraining, potentially limiting their sensitivity to subtle local structural distortions, as illustrated by \Ns.
MIRAP employs element-shared radial functions modulated solely by neighboring species, facilitating the transfer of geometric information from abundant host environments to dilute dopant environments.
These findings underscore the importance of defect-specific data and shared geometric representations in developing reliable MLIPs for complex defect systems.

Using the validated MIRAP model, we identified a nearly flat energy landscape near the saddle point of \Ns reorientation and distinct vacancy capture mechanisms arising from the contrasting mobilities of vacancies and interstitials.
Because \Ns, \Ni and \Ci compete for the same vacancies, even low concentrations of the much faster interstitials may substantially reduce the NV-center yield.
The simulations also reveal the stochastic nature of defect capture, as diffusion can drive defects apart even at short initial separations.
This dominance of diffusive transport suggests that these competing processes could be coarse-grained using first-passage and reaction--diffusion theory, linking microscopic defect mobilities to macroscopic reaction kinetics and predicting how defect concentrations, initial spatial correlations, and annealing protocols influence the relative probabilities of different outcomes.

These findings demonstrate how accurate and efficient MLIPs can bridge defect energetics and long-timescale dynamics, advancing predictive modeling of defect evolution and color-center formation in diamond.
Several limitations remain.
Some configurations in the training dataset, particularly those involving undercoordinated carbon atoms, may exhibit multireference character~\cite{cherati2025mono}.
Such electronic-structure uncertainties may affect the underlying potential energy surface; for example, the V migration and NV flip barriers change by 0.3--0.4~eV with the spin state, whereas the \Ns barriers do not (Fig.~S4).
A more rigorous treatment of explicitly spin-dependent phenomena is beyond the scope of the present study, which focuses primarily on structural evolution and defect kinetics.
In addition, the present study is restricted to neutral defects.
Extending this approach to charged defects such as NV$^-$, of particular relevance to quantum applications, will require charge-state-specific training data and charge-aware MLIPs incorporating long-range electrostatics, ideally combined with an explicit treatment of spin.

\section*{Methods}

\subsection*{MLIP developments}

The training dataset comprises 1,733 nitrogen-related defect configurations and 2,140 configurations from our previous carbon-interstitial dataset~\cite{chang_2026_arxiv}, totaling 3,873 structures.
The nitrogen-related configurations were initially generated by substituting or removing atoms near defect centers, followed by iterative active learning using MD annealing, minima hopping, and NEB calculations (Supplementary Note~1).
NEP models were retrained after each iteration to guide subsequent sampling.
All structures were labeled with energies, forces, and virials calculated using VASP~\cite{hafner2008ab} with the Perdew--Burke--Ernzerhof (PBE) functional~\cite{Perdew1996-jn}, 
a plane-wave cutoff of 550~eV, a $\Gamma$-centered $k$-point mesh with a spacing of 0.2~\AA$^{-1}$, and spin polarization, following the same DFT settings as our previous work~\cite{chang_2026_arxiv}.
All defects were adiabatically treated in their neutral charge states.
Gaussian smearing of 0.04~eV and the default initial magnetic moments were used, with the total moment unconstrained.

All MLIPs were trained on this dataset for the elements C and N.
From scratch, we trained NEP~\cite{song2024general,xu2025gpumd} using TorchNEP~\cite{wu2026torchnep} version, MACE~\cite{batatia2206mace}, MatterSim~\cite{yang2024mattersim}, GRACE~\cite{PhysRevX.14.021036} and MIRAP~\cite{mirap}.
Among these models, MIRAP (moment-invariant radial--angular potential~\cite{mirap}) is a recently developed MLIP that maps rotationally invariant contractions of radial--angular moments of local atomic environments to atomic energies through a fitting network shared by all elements, with its architecture co-designed for efficient GPU execution in LAMMPS~\cite{thompson2022lammps} (\texttt{pair\_style mirap/kk}).
We use its XL tier (MIRAP-XL), which adds one invariant message-passing layer between the descriptor and the fitting network.
For MACE, MatterSim and GRACE, we also fine-tuned the foundation models MACE-MP-0b3 (medium)~\cite{batatia2023foundation}, MatterSim-v1.0.0-1M~\cite{yang2024mattersim} and GRACE-2L-OMAT-medium-ft-AM~\cite{lysogorskiy2025grace} on the same dataset (denoted -FT), and evaluated them without further training (zero-shot).
Within each framework, the from-scratch and fine-tuned models share the architecture and cutoff of the foundation model.
All models were trained in two stages, with a higher energy weight in the second stage to improve energy accuracy.
For NEP, MACE, MatterSim and GRACE, forces were weighted more heavily than energies in the first stage; in the second, the weighting was reversed and the learning rate reduced by a factor of ten.
MIRAP followed its recommended recipe, in which the energy weight is increased tenfold for the last third of the training steps while the cosine learning-rate decay continues.
All training settings and training times are summarized in Supplementary Note~2.1.
Note that we considered only the standard versions of these MLIPs, and their charge-aware, spin-aware, or other variants may yield different results.

\subsection*{Representation analysis}

\textit{\textbf{Representations}}
The atomic representation $\mathbf{x}_i$ was extracted from the features used as input to the energy readout of each model, without further processing.
Specifically, we used the concatenated invariant node features from all interaction layers for MACE (256 dimensions, the components used by its per-layer energy readouts);
the atomic features after the final graph convolution for MatterSim (128 dimensions); 
the concatenated RMS-normalized invariant features from both layers for GRACE (34 dimensions); 
and the standardized descriptor (824 dimensions) concatenated with the message-passing features (1,016 dimensions) for MIRAP (1,840 dimensions; the 32-dimensional element embedding appended to the network input is not included).
The same representation definition was applied to the zero-shot, fine-tuned, and from-scratch versions of each architecture.

For representation analysis, we selected 118,597 atoms from the 3,873 training structures, including all N atoms, all undercoordinated or overcoordinated C atoms, all fourfold-coordinated C atoms bonded to N, and eight randomly selected remaining fourfold-coordinated C atoms per structure.
The coordination number (CN) was defined as the number of neighboring atoms within 1.85~\AA.
The representations of these atoms were analyzed using PCA method, a linear dimensionality reduction technique that projects high-dimensional data onto orthogonal directions of maximum variance and is widely used to visualize the structural diversity of MLIP training datasets and compare atomic environments~\cite{chang2024minimizing,chang2024ab}.

\textit{\textbf{Element share}}
For 20,000 randomly chosen atoms, the share of the representation variance explained by the element is
\begin{equation}
  \eta^2 = \frac{\sum_{g\in\{\mathrm{C},\mathrm{N}\}} n_g \left\lVert \boldsymbol{\mu}_g - \boldsymbol{\mu} \right\rVert^2}
               {\sum_i \left\lVert \mathbf{x}_i - \boldsymbol{\mu} \right\rVert^2},
\end{equation}
where $\boldsymbol{\mu}$ is the mean representation of all atoms, and $\boldsymbol{\mu}_g$ and $n_g$ are the mean representation and the number of atoms of element $g$.
$\eta^2$ is the ratio of the traces of the between-element and total scatter matrices; it is 0 if the element cannot be distinguished on average and 1 if all variance arises from the element.

\textit{\textbf{Path sensitivity}}
Let $\mathbf{c}_4$ and $\mathbf{c}_3$ be the mean representations of the 4- and 3-coordinated N atoms of the training set, 
and $\mathbf{x}_\mathrm{N}(T_d)$ and $\mathbf{x}_\mathrm{N}(C_{3v})$ denote the representations of the N atom in the two end configurations of the DFT \Ns $T_d \rightarrow C_{3v}$ path (15 configurations). 
The path sensitivity is
\begin{equation}
  S = \frac{\left\lVert \mathbf{x}_\mathrm{N}(C_{3v}) - \mathbf{x}_\mathrm{N}(T_d) \right\rVert}
           {\left\lVert \mathbf{c}_3 - \mathbf{c}_4 \right\rVert},
\end{equation}
evaluated in the full representation space.
Normalizing by the separation of the two coordination classes makes $S$ independent of the dimension and scale of each representation.

\textit{\textbf{Linear probe for MIRAP}}
To assess the transferability of geometric information from C to N environments, we used linear probes to predict three local structural properties from atomic representations $\mathbf{x}_i$: the shortest bond length, the mean bond length, and the root-mean-square deviation of bond angles from the ideal tetrahedral angle of $109.47^\circ$, using a neighbor cutoff of 1.85~\AA.

For each property $y$, the probe predicts $\hat{y}_i=\mathbf{w}^{\top}\tilde{\mathbf{x}}_i+b$, where $\tilde{\mathbf{x}}_i$ is the MIRAP representation $\mathbf{x}_i$ standardized with the mean and standard deviation of the C atoms used for fitting.
The weights $\mathbf{w}$ and bias $b$ were fitted to 8,000 randomly selected C atoms by ridge regression, with the regularization strength chosen by leave-one-out cross-validation among 15 logarithmically spaced values from $10^{-3}$ to $10^{4}$.
The fitted probe, including the standardization, was then applied to 8,000 randomly selected N atoms without refitting.
Prediction accuracy was evaluated using the coefficient of determination, $R^2$.

The analysis was repeated for \textit{untrained} MIRAP models with three independent random initializations, retaining the same architecture and descriptor normalization but without optimizing the trainable parameters.
For each initialization, separate probes were fitted to C representations and applied to N atoms.

\subsection*{MD simulations}
All MIRAP-driven MD simulations were performed using LAMMPS~\cite{thompson2022lammps} with the \texttt{mirap/kk} pair style and a time step of 1~fs.
Temperature and pressure were controlled by Nos\'e--Hoover thermostats and barostats with damping times of 0.1 and 1~ps, respectively.
Atomic visualization and MD post-processing were achieved using MDAPY~\cite{wu2023mdapy}.

\textit{\textbf{Reorientation of \Ns}}
The MD simulations in Fig.~\ref{fig:fig7} were performed in a $5\times5\times5$ supercell (1,000 atoms) containing a single \Ns under the $NVT$ ensemble.
A reorientation event was identified when the longest N--C bond ($>1.85$~\AA) switched between neighboring C atoms.
Reorientation rates were fitted to the Arrhenius equation using weighted least squares, with uncertainties estimated as twice the standard error across independent trajectories.
For Fig.~\ref{fig:fig7}d, configurations at 800~K were selected within 100~fs of each reorientation event, requiring $|d_{\mathrm{N-C}_a}-d_{\mathrm{N-C}_b}|<0.15$~\AA\ to retain only configurations near the crossing region rather than in the $C_{3v}$ wells.

The HTST rate in Fig.~\ref{fig:fig7}a was computed as $k=3\nu^*\exp(-E_\mathrm{b}/k_\mathrm{B}T)$, where $E_\mathrm{b}=0.71$~eV is the DFT barrier and the factor of 3 accounts for the three equivalent target orientations.
The attempt frequency was obtained from Vineyard's expression~\cite{vineyard1957frequency},
$\nu^*=\prod_{i=1}^{3N-3}\nu_i^\mathrm{min}/\prod_{j=1}^{3N-4}\nu_j^\mathrm{TS}$,
excluding translational zero modes and the unstable saddle-point mode.
The $C_{2v}$ saddle point was located using the dimer method, and the MIRAP Hessians were evaluated by finite differences with 0.01~\AA{} displacements in a $4\times4\times4$ supercell (512 atoms).
Because a full PBE Hessian of the 512-atom supercell is computationally prohibitive, the PBE attempt frequency was estimated from partial Hessians including the N atom and its 28 neighbors within 3.2~\AA, computed with both PBE and MIRAP at their respective minimum and saddle-point structures: $\nu^*_\mathrm{PBE}=\nu^*_\mathrm{MIRAP}\times\nu^{*,\mathrm{partial}}_\mathrm{PBE}/\nu^{*,\mathrm{partial}}_\mathrm{MIRAP}=2.5\times10^{14}$~s$^{-1}$.

\textit{\textbf{Defect diffusion}}
The diffusion coefficients of \V, \Ci, and \Ni in Fig.~\ref{fig:fig8}a were determined from MD simulations in $5\times5\times5$ supercells under the $NVT$ ensemble, using five independent 5-ns trajectories per defect and temperature.
Both interstitials were initialized in the $\langle001\rangle$-split configuration.
Defect positions were identified every 0.25~ps using Wigner--Seitz analysis, as the empty site for \V and the doubly occupied site for \Ci and \Ni.
The diffusion coefficient $D$ was obtained from the linear regime of the mean-squared displacement of the unwrapped defect position, $\langle r^2\rangle = 6Dt$.
Activation energies were then obtained from Arrhenius fits weighted by the standard errors across trajectories.

\textit{\textbf{Defect--vacancy recombination}}
Vacancy capture (Figs.~\ref{fig:fig8}b--d and \ref{fig:fig9}) was simulated in $12\times12\times12$ supercells at 3000~K and zero pressure under the NPT ensemble.
Each initial configuration contained a vacancy and one of three defects (\Ci, \Ni, or \Ns), with the interstitials initialized in the $\langle001\rangle$-split configuration.
The vacancy was placed at a randomly selected lattice site at a prescribed separation of 2.96, 5.86, 9.11, 11.95, 15.98, or 19.95~\AA, followed by structural relaxation.
Defects were tracked every 2~ps using Wigner--Seitz analysis.
For \Ci and \Ni, capture was identified when neither a vacancy nor a doubly occupied site remained for three consecutive frames; for \Ns, capture occurred when the vacancy reached a nearest-neighbor site of N.
Capture involving periodic images was identified from unwrapped trajectories.
For such events, the image vector $\mathbf{n}$ in $d_\mathrm{unwrap} = |\mathbf{r}_0 + \mathbf{n}L|$ was obtained from the unwrapped positions of the defect and the vacancy at capture.
Captures after 20~ns were not considered.

\textit{\textbf{KMC simulations}}
As a noninteracting reference, KMC simulations of random walks were performed on the diamond lattice of an infinite crystal.
Vacancies and interstitials (\Ci or \Ni) hopped independently to randomly selected nearest-neighbor sites, while \Ns remained fixed.
The hopping rate of each mobile defect was set to $\Gamma=6D/\lambda^2$, where $D$ is its diffusion coefficient at 3000~K obtained from the Arrhenius fits in Fig.~\ref{fig:fig8}a and $\lambda$ is the nearest-neighbor distance.
At each KMC step, a hopping event was sampled with probability proportional to its rate, and the simulation time was advanced by $\Delta t=-\ln u/\Gamma_\mathrm{tot}$, where $u$ is a uniform random number in $(0,1]$ and $\Gamma_\mathrm{tot}$ is the sum of the hopping rates of all mobile defects.
Initial separations ranged from 2.96 to 150~\AA\ (up to 30~\AA\ for \Ns), with a maximum simulation time of 20~ns, matching the MD simulations.
Capture was defined as the vacancy reaching a nearest-neighbor site of \Ns or approaching within 2.6~\AA\ of \Ci or \Ni, consistent with the MD criteria.
For each initial separation, $2\times10^4$--$2.5\times10^5$ independent trajectories were simulated.

\section*{Acknowledgments}
This work was supported by the Academy of Finland through grants 370057 and 373647, and by the European Union and the European Innovation Council through the Horizon Europe project QRC-4-ESP (Grant No. 101129663), and EU Horizon Europe Quest project (No. 101156088). 
A.H. and M.K. were supported by the Research Council of Finland (Flagship of Advanced Mathematics for Sensing Imaging and Modeling, grant 358944) and by Foundation PS.
We gratefully acknowledge CSC--IT Center for Science Ltd., Finland, and the Aalto Science--IT project for providing the computational resources and computing time used in this work.

\section*{Author contributions}
\textbf{X. C.} constructed the dataset, developed the MLIP model, performed formal analysis, visualized the results, and wrote the original manuscript draft.
\textbf{Y. W.} designed and developed the MIRAP framework and contributed to the interpretation of the results.
\textbf{A. H.} contributed to validation and extensively reviewed and edited the manuscript.
\textbf{M. K.} and \textbf{M. A.} contributed to technical aspects, and reviewed and edited the manuscript.
\textbf{T. A.-N.} supervised the project, acquired funding, provided resources, managed project administration, and reviewed and edited the manuscript.

\section*{Data availability}
All data supporting the conclusions of this study are provided in the Article, Supplementary Information, and associated Source Data files.
The training dataset and trained interatomic potential models will be deposited in the Github repository upon publication.

\section*{Code availability}
The code used for dataset construction, MLIP training, and data analysis, together with the trained potential models, will be made publicly available on GitHub upon acceptance of the manuscript.

\section*{Competing interests}
The authors declare no competing interests.

\bibliography{main}

@article{chen2025simulating,
  title={Simulating the dynamics of \text{NV$^-$} formation in diamond in the presence of carbon self-interstitials},
  author={Chen, Guangzhao and Prentice, Joseph CA and Smith, Jason M},
  journal={npj Comput. Mater.},
  volume={11},
  number={1},
  pages={157},
  year={2025},
  publisher={Nature Publishing Group UK London}
}

@article{cherati2025mono,
  title={From mono-to hexa-interstitials: Computational insights into carbon defects in diamond},
  author={Cherati, Nima Ghafari and Hashemi, Arsalan and Gali, {\'A}d{\'a}m},
  journal={Phys. Rev. Res.},
  volume={8},
  number={2},
  pages={023088},
  year={2026},
  publisher={APS}
}

@article{davies1970aggregation,
  title={Aggregation of nitrogen in diamond},
  author={Davies, Gordon},
  journal={Nature},
  volume={228},
  number={5273},
  pages={758--758},
  year={1970},
  publisher={Nature Publishing Group UK London}
}

@article{ashfold2020nitrogen,
  title={Nitrogen in diamond},
  author={Ashfold, Michael NR and Goss, Jonathan P and Green, Ben L and May, Paul W and Newton, Mark E and Peaker, Chloe V},
  journal={Chem. Rev.},
  volume={120},
  number={12},
  pages={5745--5794},
  year={2020},
  publisher={ACS Publications}
}

@article{hafner2008ab,
  title={$\emph{Ab initio}$ simulations of materials using {VASP}: density-functional theory and beyond},
  author={Hafner, J{\"u}rgen},
  journal={J. Comput. Chem.},
  volume={29},
  number={13},
  pages={2044--2078},
  year={2008},
  publisher={Wiley Online Library}
}

@ARTICLE{Perdew1996-jn,
  title={Generalized gradient approximation made simple},
  author={Perdew, John P and Burke, Kieron and Ernzerhof, Matthias},
  journal={Phys. Rev. Lett.},
  volume={77},
  number={18},
  pages={3865},
  year={1996},
  publisher={APS}
}

@article{wu2023mdapy,
  title={{MDAPY}: a flexible and efficient analysis software for molecular dynamics simulations},
  author={Wu, Yong-Chao and Shao, Jian-Li},
  journal={Comput. Phys. Commun.},
  volume={290},
  pages={108764},
  year={2023},
  publisher={Elsevier}
}

@article{batatia2206mace,
  title={\text{MACE}: Higher order equivariant message passing neural networks for fast and accurate force fields},
  author={Batatia, Ilyes and Kovacs, David P and Simm, Gregor and Ortner, Christoph and Cs{\'a}nyi, G{\'a}bor},
  journal={Adv. Neural Inf. Process. Syst.},
  volume={35},
  pages={11423--11436},
  year={2022}
}

@article{yang2024mattersim,
      title={\text{MatterSim}: A Deep Learning Atomistic Model Across Elements, Temperatures and Pressures},
      author={Han Yang and Chenxi Hu and Yichi Zhou and Xixian Liu and Yu Shi and Jielan Li and Guanzhi Li and Zekun Chen and Shuizhou Chen and Claudio Zeni and Matthew Horton and Robert Pinsler and Andrew Fowler and Daniel Zügner and Tian Xie and Jake Smith and Lixin Sun and Qian Wang and Lingyu Kong and Chang Liu and Hongxia Hao and Ziheng Lu},
      year={2024},
      OPTeprint={2405.04967},
      archivePrefix={arXiv},
      primaryClass={cond-mat.mtrl-sci},
      OPTurl={https://arxiv.org/abs/2405.04967},
      journal={arXiv:2405.04967}
}

@article{PhysRevX.14.021036,
  title = {Graph Atomic Cluster Expansion for Semilocal Interactions beyond Equivariant Message Passing},
  author = {Bochkarev, Anton and Lysogorskiy, Yury and Drautz, Ralf},
  journal = {Phys. Rev. X},
  volume = {14},
  issue = {2},
  pages = {021036},
  numpages = {28},
  year = {2024},
  month = {Jun},
  publisher = {American Physical Society},
  OPTdoi = {10.1103/PhysRevX.14.021036},
  url = {https://link.aps.org/doi/10.1103/PhysRevX.14.021036}
}

@article{smp1-21fs,
  title = {Charge dynamics at nitrogen impurities and nitrogen-vacancy centers in diamond},
  author = {Vishwakarma, Chandan Kumar and Nangoi, J. K. and Turiansky, Mark E. and Walle, Chris G. Van de},
  journal = {Phys. Rev. B},
  volume={114},
  number={19},
  pages={194104},
  year={2026},
  publisher={APS}
}

@article{dickmann2026defect,
  title={Defect evolution in nitrogen-implanted \text{CVD} diamond during thermal annealing: The formation of \text{NV} centers and vacancy clusters},
  author={Dickmann, Marcel and Helm, Ricardo and Egger, Werner and Mitteneder, Johannes and Sperr, Peter and Mayerhofer, Michael and Butterling, Maik and Hirschmann, Eric and Liedke, Maciej Oskar and Wagner, Andreas and others},
  journal={Mater. Des.},
  pages={115422},
  year={2026},
  volume={262},
  publisher={Elsevier}
}

@article{liu2026cation,
  title={Cation vacancies with and without \text{O--O} dimerization: Identifying reconstructed defect configurations in metal oxides},
  author={Liu, Taifeng and Zhang, Xingfan and Abdul Nasir, Jamal and Hou, Qing and Morgan, Liam and Guan, Jingcheng and Durrant, Thomas and Lu, You and Keal, Thomas W and Buckeridge, John and others},
  journal={J. Am. Chem. Soc.},
  volume={148},
  number={41},
  pages={44973--44983},
  year={2026},
  publisher={ACS Publications}
}

@article{li2026platonic,
  title={Platonic representation of foundation machine learning interatomic potentials},
  author={Li, Zhenzhu and Walsh, Aron},
  journal={Nat. Mach. Intell.},
  volume={8},
  pages={1--11},
  year={2026},
  publisher={Nature Publishing Group UK, London}
}

@article{breuer1996energy,
  title={Energy barrier to reorientation of the substitutional nitrogen in diamond},
  author={Breuer, SJ and Briddon, PR},
  journal={Phys. Rev. B},
  volume={53},
  number={12},
  pages={7819},
  year={1996},
  publisher={APS}
}

@article{FANCIULLI199627,
title = {Nitrogen in diamond thin films},
journal = {{Physica B}},
volume = {229},
number = {1},
pages = {27-36},
year = {1996},
issn = {0921-4526},
OPTdoi = {https://doi.org/10.1016/S0921-4526(96)00506-6},
url = {https://www.sciencedirect.com/science/article/pii/S0921452696005066},
author = {M. Fanciulli and S. Jin and T.D. Moustakas},

}

@article{PhysRevLett.47.954,
  title = {Reorientation of Nitrogen in Type-$\mathrm{I}b$ Diamond by Thermal Excitation and Tunneling},
  author = {Ammerlaan, C. A. J. and Burgemeister, E. A.},
  journal = {Phys. Rev. Lett.},
  volume = {47},
  issue = {13},
  pages = {954--957},
  numpages = {0},
  year = {1981},
  month = {Sep},
  publisher = {American Physical Society},
  OPTdoi = {10.1103/PhysRevLett.47.954},
  url = {https://link.aps.org/doi/10.1103/PhysRevLett.47.954}
}

@article{chang2024minimizing,
  title={Minimizing redundancy and data requirements of machine learning potential: a case study in interface combustion},
  author={Chang, Xiaoya and Zhang, Di and Chu, Qingzhao and Chen, Dongping},
  journal={J. Chem. Theory Comput.},
  volume={20},
  number={15},
  pages={6813--6825},
  year={2024},
  publisher={ACS Publications}
}

@article{wu2026torchnep,
  title={{TorchNEP}: Ultra-Efficient and Accurate Training of Neuroevolution Potentials},
  author={Wu, Yong-Chao and Chang, Xiaoya and M{\"a}kinen, Tero and Esfandiarpour, Amin and Shao, Jian-Li and Ala-Nissila, Tapio and Fan, Zheyong and Alava, Mikko},
  journal={arXiv:2606.19557},
  year={2026}
}

@article{batatia2023foundation,
    author = {Batatia, Ilyes and Benner, Philipp and Chiang, Yuan and Elena, Alin M. and Kovács, Dávid P. and Riebesell, Janosh and Advincula, Xavier R. and Asta, Mark and Avaylon, Matthew and Baldwin, William J. and Berger, Fabian and Bernstein, Noam and Bhowmik, Arghya and Bigi, Filippo and Blau, Samuel M. and Cărare, Vlad and Ceriotti, Michele and Chong, Sanggyu and Darby, James P. and De, Sandip and Della Pia, Flaviano and Deringer, Volker L. and Elijošius, Rokas and El-Machachi, Zakariya and Fako, Edvin and Falcioni, Fabio and Ferrari, Andrea C. and Gardner, John L. A. and Gawkowski, Mikołaj J. and Genreith-Schriever, Annalena and George, Janine and Goodall, Rhys E. A. and Grandel, Jonas and Grey, Clare P. and Grigorev, Petr and Han, Shuang and Handley, Will and Heenen, Hendrik H. and Hermansson, Kersti and Ho, Cheuk Hin and Hofmann, Stephan and Holm, Christian and Jaafar, Jad and Jakob, Konstantin S. and Jung, Hyunwook and Kapil, Venkat and Kaplan, Aaron D. and Karimitari, Nima and Kermode, James R. and Kourtis, Panagiotis and Kroupa, Namu and Kullgren, Jolla and Kuner, Matthew C. and Kuryla, Domantas and Liepuoniute, Guoda and Lin, Chen and Margraf, Johannes T. and Magdău, Ioan-Bogdan and Michaelides, Angelos and Moore, J. Harry and Naik, Aakash A. and Niblett, Samuel P. and Norwood, Sam Walton and O’Neill, Niamh and Ortner, Christoph and Persson, Kristin A. and Reuter, Karsten and Rosen, Andrew S. and Rosset, Louise A. M. and Schaaf, Lars L. and Schran, Christoph and Shi, Benjamin X. and Sivonxay, Eric and Stenczel, Tamás K. and Sutton, Christopher and Svahn, Viktor and Swinburne, Thomas D. and Tilly, Jules and van der Oord, Cas and Vargas, Santiago and Varga-Umbrich, Eszter and Vegge, Tejs and Vondrák, Martin and Wang, Yangshuai and Witt, William C. and Wolf, Thomas and Zills, Fabian and Csányi, Gábor},
    title = {A foundation model for atomistic materials chemistry},
    journal = {J. Chem. Phys.},
    volume = {163},
    number = {18},
    pages = {184110},
    year = {2025},
    month = {11},
    issn = {0021-9606},
    OPTdoi = {10.1063/5.0297006},
    url = {https://doi.org/10.1063/5.0297006},
}

@article{lysogorskiy2025grace,
  title={Graph atomic cluster expansion for foundational machine learning interatomic potentials},
  author={Lysogorskiy, Yury and Bochkarev, Anton and Drautz, Ralf},
  journal={npj Comput. Mater.},
  volume={12},
  number={1},
  pages={114},
  year={2026},
  publisher={Nature Publishing Group UK, London}
}

@Article{chang_2026_arxiv,
    title = "Machine-learning-driven kinetic discovery of carbon interstitial color centers in diamond",
    author = "Xiaoya Chang and Nima Ghafari Cherati and Arsalan Hashemi and Mikko Karttunen and {\'A}d{\'a}m Gali and Tapio Ala-Nissila",
    journal = "arXiv:2606.19600", year = "2026"
}

@Article{mirap,
    title = "Co-designing interatomic potentials with molecular dynamics shifts the accuracy--speed {Pareto} frontier",
    author={Wu, Yongchao and Chang, Xiaoya and M{\"a}kinen, Tero and Esfandiarpour, Amin and Ala-Nissila, Tapio and Alava, Mikko},
    journal={arXiv preprint arXiv:2612.16718},  
    year = "2026"
}

@article{vineyard1957frequency,
  author  = {Vineyard, George H.},
  title   = {Frequency factors and isotope effects in solid state rate processes},
  journal = {J. Phys. Chem. Solids},
  volume  = {3},
  number  = {1--2},
  pages   = {121--127},
  year    = {1957},
  OPTdoi     = {10.1016/0022-3697(57)90059-8}
}

@article{thompson2022lammps,
  title   = {{LAMMPS} -- a flexible simulation tool for particle-based materials modeling at the atomic, meso, and continuum scales},
  author  = {Thompson, Aidan P. and Aktulga, H. Metin and Berger, Richard and Bolintineanu, Dan S. and Brown, W. Michael and Crozier, Paul S. and in 't Veld, Pieter J. and Kohlmeyer, Axel and Moore, Stan G. and Nguyen, Trung Dac and Shan, Ray and Stevens, Mark J. and Tranchida, Julien and Trott, Christian and Plimpton, Steven J.},
  journal = {Comput. Phys. Commun.},
  volume  = {271},
  pages   = {108171},
  year    = {2022},
  OPTdoi     = {10.1016/j.cpc.2021.108171}
}

@article{davies1992vacancy,
  title   = {Vacancy-related centers in diamond},
  author  = {Davies, G. and Lawson, S. C. and Collins, A. T. and Mainwood, A. and Sharp, S. J.},
  journal = {Phys. Rev. B},
  volume  = {46},
  number  = {20},
  pages   = {13157--13170},
  year    = {1992},
  OPTdoi     = {10.1103/PhysRevB.46.13157}
}

@article{solin1970raman,
  title = {\text{Raman} Spectrum of Diamond},
  author = {Solin, S. A. and Ramdas, A. K.},
  journal = {Phys. Rev. B},
  volume = {1},
  number = {4},
  pages = {1687--1698},
  year = {1970},
  OPTdoi = {10.1103/PhysRevB.1.1687}
}

@article{huang2026machine,
  title={Machine Learning-Assisted Discovery of Carbon-Related Defect Formation Mechanisms in Diamond},
  author={Huang, Grace and Fivecoat, Christopher and Xu, Xun and Wang, Mengen},
  journal={arXiv:2610.26301},
  year={2026}
}

@article{onoda2017diffusion,
  title={Diffusion of Vacancies Created by High-Energy Heavy Ion Strike Into Diamond},
  author={Onoda, Shinobu and Tatsumi, Kazumasa and Haruyama, Moriyoshi and Teraji, Tokuyuki and Isoya, Junichi and Kada, Wataru and Ohshima, Takeshi and Hanaizumi, Osamu},
  journal={Phys. Status Solidi A},
  volume={214},
  number={11},
  pages={1700160},
  year={2017},
  publisher={Wiley Online Library}
}

@article{ivady2026defects,
  title={Defects in solids for quantum technologies},
  author={Iv{\'a}dy, Viktor and Abrikosov, Igor A and Gali, {\'A}d{\'a}m},
  journal={J. Appl. Phys.},
  volume={140},
  number={17},
  pages={170402},
  year={2026},
  publisher={AIP Publishing}
}

@article{johnson2025nitrogen,
  title={The nitrogen-vacancy-nitrogen color center: a ubiquitous visible and near-infrared-\text{II} quantum emitter in nitrogen-doped diamond},
  author={Johnson, Brett C and de Vries, Mitchell O and Healey, Alexander J and Capelli, Marco and Manian, Anjay and Thalassinos, Giannis and Abraham, Amanda N and Hapuarachchi, Harini and Luo, Tingpeng and Mochalin, Vadym N and others},
  journal={ACS Nano},
  volume={19},
  number={20},
  pages={19046--19056},
  year={2025},
  publisher={ACS Publications}
}

@article{jones2015diffusion,
  title={Diffusion of nitrogen in diamond and the formation of \text{A}-centres},
  author={Jones, RGJP and Goss, JP and Pinto, H and Palmer, DW},
  journal={Diam. Relat. Mater.},
  volume={53},
  pages={35--39},
  year={2015},
  publisher={Elsevier}
}

@article{berger2025screening,
  title={Screening of Material Defects using Universal Machine-Learning Interatomic Potentials},
  author={Berger, Ethan and Bagheri, Mohammad and Komsa, Hannu-Pekka},
  journal={Small},
  volume={21},
  number={37},
  pages={e03956},
  year={2025},
  publisher={Wiley Online Library}
}

@article{mosquera2024machine,
  title={Machine-learning structural reconstructions for accelerated point defect calculations},
  author={Mosquera-Lois, Irea and Kavanagh, Se{\'a}n R and Ganose, Alex M and Walsh, Aron},
  journal={npj Comput. Mater.},
  volume={10},
  number={1},
  pages={121},
  year={2024},
  publisher={Nature Publishing Group UK, London}
}

@article{mosquera2025point,
  title={Point defect formation at finite temperatures with machine learning force fields},
  author={Mosquera-Lois, Irea and Klarbring, Johan and Walsh, Aron},
  journal={Chem. Sci.},
  volume={16},
  number={20},
  pages={8878--8888},
  year={2025},
  publisher={The Royal Society of Chemistry}
}

@article{gali2019ab,
  title={Ab initio theory of the nitrogen-vacancy center in diamond},
  author={Gali, {\'A}d{\'a}m},
  journal={Nanophotonics},
  volume={8},
  number={11},
  pages={1907--1943},
  year={2019},
  publisher={De Gruyter}
}

@article{bartok2013representing,
  title={On representing chemical environments},
  author={Bart{\'o}k, Albert P and Kondor, Risi and Cs{\'a}nyi, G{\'a}bor},
  journal={Phys. Rev. B},
  volume={87},
  number={18},
  pages={184115},
  year={2013},
  publisher={APS}
}

@article{drautz2019atomic,
  title={Atomic cluster expansion for accurate and transferable interatomic potentials},
  author={Drautz, Ralf},
  journal={Phys. Rev. B},
  volume={99},
  number={1},
  pages={014104},
  year={2019},
  publisher={APS}
}

@article{chorna2026comparing,
  title={Comparing the Latent Features of Universal Machine-Learning Interatomic Potentials},
  author={Chorna, Sofiia and Tisi, Davide and Malosso, Cesare and How, Wei Bin and Ceriotti, Michele and Chong, Sanggyu},
  journal={Adv. Intell. Syst.},
  volume={8},
  number={5},
  pages={e202501497},
  year={2026},
  publisher={Wiley Online Library}
}

@article{ivady2018first,
  title={First principles calculation of spin-related quantities for point defect qubit research},
  author={Iv{\'a}dy, Viktor and Abrikosov, Igor A and Gali, Adam},
  journal={npj Comput. Mater.},
  volume={4},
  number={1},
  pages={76},
  year={2018},
  publisher={Nature Publishing Group UK, London}
}

@article{chang2024ab,
  title={Ab initio driven exploration on the thermal properties of \text{Al--Li} alloy},
  author={Chang, Xiaoya and Wu, Yongchao and Chu, Qingzhao and Zhang, Gang and Chen, Dongping},
  journal={ACS Appl. Mater. Interfaces},
  volume={16},
  number={12},
  pages={14954--14964},
  year={2024},
  publisher={ACS Publications}
}

@article{doherty2013nitrogen,
  title={The nitrogen-vacancy colour centre in diamond},
  author={Doherty, Marcus W and Manson, Neil B and Delaney, Paul and Jelezko, Fedor and Wrachtrup, J{\"o}rg and Hollenberg, Lloyd CL},
  journal={Phys. Rep.},
  volume={528},
  number={1},
  pages={1--45},
  year={2013},
  publisher={Elsevier}
}

@article{fang2026towards,
  title={Towards the predictive design of quantum defects for next-generation quantum technologies},
  author={Fang, Zhenyao and Yan, Qimin},
  journal={Commun. Mater.},
  volume={7},
  number={1},
  pages={155},
  year={2026},
  publisher={Nature Publishing Group}
}

@article{awschalom2018quantum,
  title={Quantum technologies with optically interfaced solid-state spins},
  author={Awschalom, David D and Hanson, Ronald and Wrachtrup, J{\"o}rg and Zhou, Brian B},
  journal={Nat. Photonics},
  volume={12},
  number={9},
  pages={516--527},
  year={2018},
  publisher={Nature Publishing Group UK, London}
}

@article{deak2014formation,
  title={Formation of {NV} centers in diamond: A theoretical study based on calculated transitions and migration of nitrogen and vacancy related defects},
  author={De{\'a}k, Peter and Aradi, B{\'a}lint and Kaviani, Moloud and Frauenheim, Thomas and Gali, Adam},
  journal={Phys. Rev. B},
  volume={89},
  number={7},
  pages={075203},
  year={2014},
  publisher={APS}
}

@article{zemla2020electronic,
  title={Electronic structure and magneto-optical properties of silicon-nitrogen-vacancy complexes in diamond},
  author={Zem{\l}a, Marcin Roland and Czelej, Kamil and Kami{\'n}ska, Paulina and Van de Walle, Chris G and Majewski, Jacek A},
  journal={Phys. Rev. B},
  volume={102},
  number={11},
  pages={115102},
  year={2020},
  publisher={APS}
}

@article{wang2026multifidelity,
  title={Multifidelity Machine Learning Interatomic Potentials for Charged Point Defects},
  author={Wang, Xinwei and Mosquera-Lois, Irea and Walsh, Aron},
  journal={PRX Energy},
  volume={5},
  number={4},
  pages={043001},
  year={2026},
  publisher={APS}
}

@article{hanseroth2026universal,
  title={Universal interatomic potentials as configuration-space generators for one-shot and iterative fine-tuning of ab initio-accurate material-specific models},
  author={Hänseroth, Jonas and Flötotto, Aaron and Dre{\ss}ler, Christian},
  journal={J. Phys. Chem. Lett.},
  volume={17},
  number={36},
  pages={10349--10361},
  year={2026},
  publisher={ACS Publications}
}

@article{chang2026ginzburg,
  title={A {Ginzburg--Landau} theory of intrinsic dislocation-loop formation in diamond with machine-learned atomistic simulations},
  author={Chang, Xiaoya and Hashemi, Arsalan and Cherati, Nima Ghafari and Karttunen, Mikko and Gali, Adam and Ala-Nissila, Tapio},
  journal={arXiv:2606.29055},
  year={2026}
}

@article{goss2004interstitial,
  title={Interstitial nitrogen and its complexes in diamond},
  author={Goss, JP and Briddon, PR and Papagiannidis, S and Jones, R},
  journal={Phys. Rev. B},
  volume={70},
  number={23},
  pages={235208},
  year={2004},
  publisher={APS}
}

@article{liu2026fine,
  title={Fine-tuning universal machine-learned interatomic potentials: A tutorial on methods and applications},
  author={Liu, Xiaoqing and Zeng, Kehan and Luo, Zedong and Wang, Yangshuai and Zhao, Teng and Xu, Zhenli},
  journal={J. Appl. Phys.},
  volume={139},
  number={4},
  year={2026},
  pages={041101},
  publisher={AIP Publishing}
}

@article{hanseroth2026data,
  title={Data-Efficient Construction of Material-Specific Machine-Learning Interatomic Potentials from Ab Initio Molecular Dynamics Trajectories},
  author={H{\"a}nseroth, Jonas and Dre{\ss}ler, Christian},
  journal={arXiv:2608.14899},
  year={2026}
}

@article{allers1998annealing,
  title={The annealing of interstitial-related optical centres in type {II} natural and {CVD} diamond},
  author={Allers, Lars and Collins, Alan T and Hiscock, Jonathan},
  journal={Diam. Relat. Mater.},
  volume={7},
  number={2-5},
  pages={228--232},
  year={1998},
  publisher={Elsevier}
}

@Article{li2026dpa4c,
    title = "Universal Machine-learning Molecular Dynamics at the Speed of Empirical Potentials",
    author = "Tiancheng Li and Jianming Xue and Linfeng Zhang and Duo Zhang and Han Wang",
    journal = "arXiv:2608.19041",
    year = "2026"
}

@article{xu2025gpumd,
  title={{GPUMD} 4.0: a high-performance molecular dynamics package for versatile materials simulations with machine-learned potentials},
  author={Xu, Ke and Bu, Hekai and Pan, Shuning and Lindgren, Eric and Wu, Yongchao and Wang, Yong and Liu, Jiahui and Song, Keke and Xu, Bin and Li, Yifan and others},
  journal={Mater. Genome Eng. Adv.},
  volume={3},
  number={3},
  pages={e70028},
  year={2025},
  publisher={Wiley Online Library}
}

@article{sharma2025accelerating,
  title={Accelerating point defect photo-emission calculations with machine learning interatomic potentials},
  author={Sharma, Kartikeya and Loew, Antoine and Wang, Haiyuan and Nilsson, Fredrik A and Jain, Manjari and Marques, Miguel AL and Thygesen, Kristian S},
  journal={npj Comput. Mater.},
  volume={11},
  number={1},
  pages={334},
  year={2025},
  publisher={Nature Publishing Group UK, London}
}

@article{park2022decoherence,
  title={Decoherence of nitrogen-vacancy spin ensembles in a nitrogen electron-nuclear spin bath in diamond},
  author={Park, Huijin and Lee, Junghyun and Han, Sangwook and Oh, Sangwon and Seo, Hosung},
  journal={npj Quantum Inf.},
  volume={8},
  number={1},
  pages={95},
  year={2022},
  publisher={Nature Publishing Group UK, London}
}

@article{barry2020sensitivity,
  title={Sensitivity optimization for {NV}-diamond magnetometry},
  author={Barry, John F and Schloss, Jennifer M and Bauch, Erik and Turner, Matthew J and Hart, Connor A and Pham, Linh M and Walsworth, Ronald L},
  journal={Rev. Mod. Phys.},
  volume={92},
  number={1},
  pages={015004},
  year={2020},
  publisher={APS}
}

@article{luhmann2021charge,
  title={Charge-assisted engineering of color centers in diamond},
  author={L{\"u}hmann, Tobias and Meijer, Jan and Pezzagna, S{\'e}bastien},
  journal={Phys. Status Solidi A},
  volume={218},
  number={5},
  pages={2000614},
  year={2021},
  publisher={Wiley Online Library}
}

@article{song2024general,
  title={General-purpose machine-learned potential for 16 elemental metals and their alloys},
  author={Song, Keke and Zhao, Rui and Liu, Jiahui and Wang, Yanzhou and Lindgren, Eric and Wang, Yong and Chen, Shunda and Xu, Ke and Liang, Ting and Ying, Penghua and others},
  journal={Nature Communications},
  volume={15},
  number={1},
  pages={10208},
  year={2024},
  publisher={Nature Publishing Group UK, London}
}

@article{angeletti2025hydrogen,
  title={Hydrogen diffusion in magnesium using machine learning potentials: a comparative study},
  author={Angeletti, Andrea and Leoni, Luca and Massa, Dario and Pasquini, Luca and Papanikolaou, Stefanos and Franchini, Cesare},
  journal={npj Computational Materials},
  volume={11},
  number={1},
  pages={85},
  year={2025},
  publisher={Nature Publishing Group UK, London}
}

@ARTICLE{Bersuker2013-ki,
title = "Pseudo-{Jahn--Teller} effect--a two-state paradigm in formation,
deformation, and transformation of molecular systems and solids",
author = "Bersuker, Isaac B",
journal = "Chem. Rev.",
publisher = "American Chemical Society (ACS)",
volume = 113,
number = 3,
pages = "1351--1390",
month = mar,
year = 2013,
OPTdoi = "10.1021/cr300279n",
pmid = 23301718
}

@article{PhysRevResearch.7.013278,
  title = {Sulfur in diamond and its effect on the creation of nitrogen-vacancy defect from ab initio simulations},
  author = {Cherati, Nima Ghafari and Pershin, Anton and Gali, {\'A}d{\'a}m},
  journal = {Phys. Rev. Res.},
  volume = {7},
  issue = {1},
  pages = {013278},
  year = {2025},
  OPTdoi = {10.1103/PhysRevResearch.7.013278}
}

@article{bussandri2024p1,
  title={{P1} Center Electron Spin Clusters Are Prevalent in Type {Ib} Diamonds},
  author={Bussandri, Santiago and Shimon, Daphna and Equbal, Asif and Ren, Yuhang and Takahashi, Susumu and Ramanathan, Chandrasekhar and Han, Songi},
  journal={J. Am. Chem. Soc.},
  volume={146},
  pages={5088--5099},
  year={2024}
}

\end{document}